\documentclass[11pt]{article}

\usepackage{amsmath, amsfonts, amssymb, amsthm, enumitem}
\usepackage{mathtools}

\usepackage[T1]{fontenc}
\usepackage{lmodern, microtype}
\usepackage[small]{titlesec}
\usepackage[left=1.3in, right=1.3in, top=1.2in, bottom=1.2in]{geometry}
\usepackage[
  colorlinks=true,
  pdfstartview={FitV null},
  linkcolor=blue,
  citecolor=black,
  urlcolor=blue,
  pdftitle={Smooth Ambiguity, Probabilistic Sophistication, and the Bootstrap},
  pdfauthor={Tommaso Denti and Luciano Pomatto}
]{hyperref}

\newtheorem{theorem}{Theorem}
\newtheorem{lemma}{Lemma}

\newtheorem{proposition}{Proposition}

\newtheorem{definition}{Definition}
\let\olddefinition\definition
\renewcommand{\definition}{\olddefinition\normalfont}
\theoremstyle{definition}

\newenvironment{lemmaenum}
 {\begin{enumerate}[label=\upshape(\roman*),ref=\thelemma(\roman*)]}
 {\end{enumerate}}

\makeatletter
\renewenvironment{proof}[1][\proofname]{%
  \par\pushQED{\qed}\normalfont%
  \topsep6\p@\@plus6\p@\relax
  \trivlist\item[\hskip\labelsep\bfseries#1\@addpunct{.}]%
  \ignorespaces
}{%
  \popQED\endtrivlist\@endpefalse
}
\makeatother

\usepackage{natbib}
\setcitestyle{authoryear,open={(},close={)}}

\newcommand{\dd}{\,\mathrm{d}}
\newcommand{\Var}{\mathrm{Var}}

\newcommand{\RR}{\mathbb{R}}
\newcommand{\EE}{\mathbb{E}}
\newcommand{\PP}{\mathbb{P}}
\newcommand{\F}{\mathcal{F}}

\newcommand{\DP}{\mathrm{DP}}
\newcommand{\one}{\mathbf{1}}
\newcommand{\eqd}{\,{\buildrel d \over =}\,}
\newcommand{\pref}{\succsim}

\title{\bf \Large Smooth Ambiguity, Probabilistic Sophistication, and the Bootstrap\\
\vspace{0.5cm}
}

\author{\large Tommaso Denti\thanks{NYU Stern. Email: td838@stern.nyu.edu.} \ \ \
 Luciano Pomatto\thanks{Caltech. Email: luciano@caltech.edu.}}

\date{December 23, 2026}
\begin{document}
\maketitle

\begin{abstract}
 We characterize smooth ambiguity preferences that are probabilistically sophisticated with respect to a probability measure $q$. For nonatomic $q$, this holds if and only if the preference admits a \textit{species-sampling} prior with base probability $q$. This class includes priors that are central to Bayesian nonparametric statistics, such as Dirichlet and Pitman--Yor processes. When $q$ is the empirical distribution of distinct observations, probabilistic sophistication holds if and only if the preference admits a prior generated by an \textit{exchangeably weighted bootstrap}, recasting the ordinary and Bayesian bootstraps as decision criteria under ambiguity. Under Dirichlet process priors, we obtain second-order expected utility as a special case and multiplier and Burg-entropy divergence preferences as limiting cases.
\end{abstract}

\section{Introduction}

 In the smooth ambiguity model of \citet*{klibanoff2005}, an act $f$ mapping states of the world to consequences is evaluated by
\[
    V(f) = \int_{\Delta(S)} \phi\!\left(\int_S u(f)\dd p\right)\dd\mu(p),
\]
 where $u$ is a utility index, $\phi$ reflects the decision maker's ambiguity attitude, and $\mu$ is a prior over the set $\Delta(S)$ of probability measures on the state space $S$. Just as expected utility evaluates consequences through $u$, the smooth model evaluates expected utilities through $\phi$. But while this parallel with risk suggests natural restrictions on $\phi$, such as concavity, it offers little guidance on how to specify $\mu$.
 
 The simplest approach is to posit a parametric family of probability laws and place a prior over its parameters. For example, an investor might assume that returns are normally distributed with unknown mean and variance. Yet even a diffuse prior over a model's parameters expresses complete confidence in the parametric family itself. In practice, the investor may trust her estimates of the mean and variance more than the assumption of normality.
 Concerns of this kind point toward nonparametric priors with large support on $\Delta(S)$. Because $\Delta(S)$ is typically infinite-dimensional, however, these priors are difficult to construct and analyze without additional structure.

 The statistics literature has addressed this problem in two settings. In Bayesian nonparametrics, a longstanding goal is to build priors with full support on $\Delta(S)$ that remain tractable. The Dirichlet process \citep*{ferguson1973} and its generalizations are the standard examples. Given a finite sample of observations, resampling methods such as the bootstrap \citep*{efron1979} and the Bayesian bootstrap \citep*{rubin1981} generate random perturbations of the empirical distribution without parametric assumptions.

 This paper shows that both families arise within the smooth ambiguity model from the axiom of \emph{probabilistic sophistication} \citep*{machina1992}, which requires a probability measure $q$ over states such that any two acts inducing the same distribution of consequences under $q$ are ranked equally.\footnote{While we impose probabilistic sophistication with respect to $q$ directly as an axiom, we could follow \citet*{machina1992,machina1995} and derive the existence of such a measure from more primitive assumptions on the decision maker's preference.} Two applications guide our interpretation of $q$.
 
 In robust control and the study of model misspecification \citep*{hansen2001robust,hansen2008}, the decision maker starts from a benchmark model $q$ and guards against departures from it by penalizing alternative models according to their relative entropy, as in multiplier preferences.\footnote{More recent formulations of model misspecification allow for multiple structured benchmark models alongside unstructured perturbations \citep*{cerreiavioglio2026}. That setting departs from probabilistic sophistication with respect to a single $q$; see also \citet*{al2014parametric}, \citet*{cerreiavioglio2013}, and \citet*{marinacci2015} for broader treatments of model uncertainty and robust statistics.} In data-driven robust optimization \citep*{bental2013,duchi2021}, the decision maker begins with the empirical distribution $q$ of past observations and hedges against discrepancies between $q$ and the underlying law by considering distributions within a divergence neighborhood of $q$. When departures from $q$ are measured through statistical divergences, both criteria evaluate acts solely through the distributions of consequences they induce under $q$.

 Under either reading, probabilistic sophistication expresses a form of symmetry in how ambiguity is perceived. In Ellsberg's classic thought experiments \citep*{ellsberg1961}, some events have known probabilities while others do not. In robust control and data-driven decision making, by contrast, the decision maker has little basis for regarding $q$ as more reliable on one event than on another of the same probability.

 When $q$ is nonatomic, this symmetry pins down the form of the prior (Theorem~\ref{thm:main}). A smooth preference is probabilistically sophisticated with respect to $q$ if and only if it admits a representation whose prior $\mu$ is the distribution of a random probability measure
\[
    P = W_0 q + \sum_{i=1}^\infty W_i \delta_{Z_i},
\]
where $W_0, W_1, \ldots$ are nonnegative random weights that sum to one, and $Z_1, Z_2, \ldots$ are i.i.d.\ random states with distribution $q$. The two sequences are independent. Regardless of the distribution of the weights, $\mathbb{E}[P] = q$, so $q$ is the decision maker's predictive probability. Probabilistic sophistication imposes restrictions only on the prior and is compatible with any choice of indexes $u$ and $\phi$. Moreover, because the diffuse part of $P$ is proportional to $q$, departures from $q$ are represented by random point masses at unknown states rather than by absolutely continuous perturbations of $q$.

Random measures of this form are \emph{species-sampling priors} \citep*{pitman1996}. They include the Dirichlet and Pitman--Yor processes, two central families in Bayesian nonparametrics, as well as $\varepsilon$-contamination models. One might expect a nonparametric prior centered at a nonatomic $q$ to be supported on measures with densities relative to $q$, whereas when $W_0 = 0$ every realization of $P$ is purely discrete. Yet $\mu$ assigns positive mass to every weak neighborhood of every measure in $\Delta(S)$, those with densities included, whenever $q$ and the distribution of the atomic weights have full support.

When $q = \frac{1}{n}\sum_{i=1}^n \delta_{s_i}$ is the empirical distribution of $n$ distinct observations, we obtain a finite-sample analogue (Theorem~\ref{thm:bootstrap}). A smooth preference is probabilistically sophisticated with respect to $q$ if and only if it admits a representation whose prior is the distribution of
\[
    P = \sum_{i=1}^n B_i \delta_{s_i},
\]
where the nonnegative random weights $B_1,\ldots,B_n$ sum to one and are exchangeable. Such a random measure is known as an \emph{exchangeably weighted bootstrap} \citep*{praestgaard1993}. Resampling procedures introduced to study sampling variability, including the ordinary bootstrap, the jackknife, and the Bayesian bootstrap, thus appear directly as prior beliefs for the smooth ambiguity model. With concave $\phi$, the decision maker penalizes acts whose average utility is sensitive to reweighting individual observations.

The Bayesian bootstrap provides a direct connection between the two representations. As is well known, its distribution is precisely the Dirichlet process with base probability $q$ and concentration parameter $n$. Allowing the concentration parameter $\alpha>0$ to vary independently of the sample size, and taking $q$ to be arbitrary, yields the Dirichlet process prior $\DP(\alpha q)$. Special choices and limiting regimes of $(\alpha,\phi)$ recover familiar decision criteria. For fixed $\phi$, the preference converges to expected utility under $q$ as $\alpha\to\infty$ and to second-order expected utility (expected utility under $q$ with transformed utility $\phi\circ u$) as $\alpha\to 0$. The latter also arises at every finite $\alpha$ for a power function $\phi$ matched to $\alpha$. When $\phi$ is exponential, the $\alpha\to 0$ limit coincides with Hansen--Sargent multiplier preferences, whereas letting $\alpha\to\infty$ with ambiguity aversion scaled in proportion to $\alpha$ yields Burg-entropy preferences. For nonatomic $q$, Burg-entropy preferences violate the Sure-Thing Principle and penalize sufficiently severe losses discontinuously as their baseline probability vanishes.

Mathematically, Theorem~\ref{thm:main} builds on the theory of random measures, and in particular on \citet*{kallenberg1975}. Kallenberg studies random probability measures $P$ that are symmetrically distributed with respect to a nonatomic probability measure $q$, in the sense that for every $q$-preserving transformation $T$ of $S$, the image measure $P\circ T^{-1}$ has the same distribution as $P$. He shows that the distribution of any such random measure must be a species-sampling prior. Probabilistic sophistication corresponds to the weaker assumption that $V(f\circ T)=V(f)$ for every $q$-preserving transformation $T$ and every act $f$. Because the prior $\mu$ is in general not uniquely identified by $V$, invariance of the functional does not imply invariance of the prior. Adapting Kallenberg's construction, we show that invariance of $V$ nevertheless suffices to replace the original prior with a species-sampling prior without changing the value of any act.

Proofs are collected in the appendix, together with ancillary results for the examples in Section~\ref{sec:examples}.

\section{Smooth ambiguity and probabilistic sophistication}\label{sec:setup}

 We consider a Polish space $S$ of states of the world, whose Borel subsets are called \textit{events}. Only the collection of events matters for what follows, as the topology on $S$ will enter only when describing the support of a measure. Let $X$ be a set of consequences. An \textit{act} is a function $f \colon S \to X$ with finite range such that $f^{-1}(\{x\})$ is an event for every $x\in X$. We denote by $\F$ the collection of acts. A \textit{preference} is a binary relation $\succsim$ on $\mathcal{F}$.
 
 For any Polish space $Z$, we write $\Delta(Z)$ for the set of Borel probability measures on $Z$, endowed with the topology of weak convergence. Then $\Delta(Z)$ is itself a Polish space, and its Borel $\sigma$-algebra coincides with the $\sigma$-algebra generated by the evaluation maps $p \mapsto p(B)$, with $B \subseteq Z$ Borel. 
 
 Given $p \in \Delta(S)$, we denote by $p_f$ the distribution of the consequences of $f$ under $p$, given by $p_f(x)=p(f^{-1}(\{x\}))$ for every $x\in X$.

\begin{definition}
    A preference $\pref$ on $\F$ admits a \emph{smooth representation} if there exist a function $u \colon X \to \RR$ whose range is a nondegenerate interval, a strictly increasing and continuous function $\phi \colon u(X) \to \RR$, and a probability measure $\mu \in \Delta(\Delta(S))$, such that $\pref$ is represented by
    \begin{equation}\label{eq:smooth}
        V(f) = \int_{\Delta(S)} \phi\!\left(\int_S u(f)\dd p\right)\dd\mu(p).
    \end{equation}
\end{definition}

To each prior $\mu \in \Delta(\Delta(S))$ corresponds a \emph{predictive} probability measure $\pi_\mu \in \Delta(S)$, defined as
\[
    \pi_\mu(A) = \int_{\Delta(S)} p(A)\dd\mu(p)
\]
by averaging the probability of each event under the prior.

\subsection{Random probability measures}

 It is convenient to describe a prior $\mu$ as the distribution of a random probability measure. To this end, we fix an auxiliary complete and nonatomic probability space $(\Omega,\Sigma,\PP)$, which carries no decision-theoretic meaning but serves to construct distributions.\footnote{Since $(\Omega,\Sigma,\PP)$ is nonatomic, it supports a random element taking values in any Polish space with any prescribed Borel distribution.} We write $Y\eqd Z$ if the random elements $Y$ and $Z$ have the same distribution, and $Y_n\xrightarrow{d}Y$ if the distribution of $Y_n$ converges weakly to that of $Y$.

 A \emph{random probability measure} on $S$ is a measurable map $P \colon \Omega \to \Delta(S)$. Its distribution defines a prior $\mu \in \Delta(\Delta(S))$ via
 \[
    \mu(B) = \PP\{P \in B\}, \quad B \subseteq \Delta(S)\ \text{Borel}.
 \]
 For each act $f \in \F$, we write $P_f$ for the random probability vector $(P(f^{-1}(\{x\})))_{x\in f(S)}$, with $P_f(x)=0$ for $x\notin f(S)$.

 Given $q \in \Delta(S)$, we say that $\mu$ has \emph{full $q$-support} if, for every finite Borel partition $A_1, \ldots, A_n$ of $S$ with $q(A_i) > 0$ for all $i$, the support of $(P(A_1), \ldots, P(A_n))$ is the entire probability simplex $\{w \in \RR_+^n : \sum_{i=1}^n w_i = 1\}$. When $q=\pi_\mu$, full $q$-support implies $\operatorname{supp}(\mu) = \Delta(\operatorname{supp}(q))$, identifying the latter with the closed set $\{p \in \Delta(S) : p(\operatorname{supp}(q)) = 1\}$. In particular, $\operatorname{supp}(\mu) = \Delta(S)$ whenever $\operatorname{supp}(q) = S$. The two conditions coincide for the priors studied in this paper.

\subsection{Probabilistic sophistication}

\begin{definition}\label{def:ps}
 A preference $\pref$ is \emph{probabilistically sophisticated with respect to $q \in \Delta(S)$} if for all $f,g\in\F$,
\[
                 q_f=q_g\quad\Longrightarrow\quad f\sim g.
\]
\end{definition}

Under this assumption, the decision maker ranks acts solely through the distribution of consequences they induce under $q$, yet need not evaluate them by expected utility.

Probabilistic sophistication with respect to $q$ connects the smooth ambiguity model to other literatures on uncertainty, while departing from how the model is usually applied. In risk theory, the property is known as \emph{law invariance} with respect to $q$. In decision theory, \citet*{cerreiavioglio2012} link it to second-order stochastic dominance under $q$ for uncertainty-averse preferences.\footnote{See \citet*{wang2021} and \citet*{shen2026} for extensions to families of reference probabilities and partial law invariance. Taking a different perspective, \citet*{epstein1999} treats probabilistic sophistication as the benchmark for ambiguity neutrality rather than a property compatible with ambiguity aversion.}

Within the smooth ambiguity literature, probabilistic sophistication has not been studied. In particular, it rules out asymmetries across events, such as unambiguous events or distinct sources of uncertainty, that allow us to separate uncertainty within probability models from uncertainty across them. For instance, under a nonatomic $q$, a probabilistically sophisticated smooth preference is identifiable in the sense of \citet*{denti2022} only if it reduces to second-order expected utility.

Important exceptions are \citet*{barilettoho2024} and \citet*{bariletto2025}, who study smooth ambiguity criteria with Dirichlet process priors and develop their statistical and computational properties. As Theorem~\ref{thm:main} shows, these preferences are probabilistically sophisticated with respect to their predictive probability.
 
\section{Representation theorem}\label{sec:beliefs}

\begin{theorem}\label{thm:main}
Fix a nonatomic probability $q\in\Delta(S)$ and functions
$u$ and $\phi$ as in \eqref{eq:smooth}. The following statements are equivalent.

\begin{enumerate}[label=\upshape(\roman*)]
    \item $\pref$ admits a smooth representation $(u,\phi,\mu)$
    for some prior $\mu$ and is probabilistically sophisticated
    with respect to $q$.

    \item There exist, on some probability space, nonnegative random variables $W_0,W_1,\ldots$ satisfying $\sum_{i=0}^\infty W_i =1$, and an i.i.d.\ sequence $Z_1,Z_2,\ldots$ of $S$-valued random elements with distribution $q$, independent of $(W_i)_{i\ge 0}$, such that $\pref$ is represented by
    \begin{equation}\label{eq:rep}
        V(f)=\EE\left[\phi\left(
        W_0\int_S u(f)\dd q
        +\sum_{i=1}^\infty W_i u(f(Z_i))
        \right)\right].
    \end{equation}
\end{enumerate}
\end{theorem}

 If preferences are probabilistically sophisticated with respect to $q$, then the prior $\mu$ in the smooth representation can be taken to be the distribution of the random probability measure
\begin{equation}\label{eq:randommeasure}
    P = W_0 q + \sum_{i=1}^\infty W_i \delta_{Z_i}.
\end{equation}
 In this construction, a random weight $W_0$ is placed on $q$, while the remaining weights $W_1,W_2,\ldots$ are placed on individual states $Z_1,Z_2,\ldots$, drawn independently from $q$ and independently of the weights. Thus $P$ mixes the baseline $q$ with a discrete measure.
 
 When $W_0=1$, $P=q$ and \eqref{eq:rep} reduces to expected utility under $q$; when $W_0=0$, $\mu$ puts probability one on discrete measures, so every realization of $P$ is supported on countably many states. For every event $A$, $\EE[P(A)\mid W_0,W_1,\ldots] = q(A)$, so $q$ is the predictive probability of $\mu$ whatever the distribution of the weights. These are the species-sampling priors \citep*{pitman1996}.

 The representation \eqref{eq:rep} also clarifies what uncertainty $\phi$ captures. In a general smooth model, $\phi$ reflects sensitivity to how an act's expected utility varies across competing probability laws. Under \eqref{eq:randommeasure}, however, the entire deviation from $q$-expected utility is
\[
    \int_S u(f)\dd P - \int_S u(f)\dd q = \sum_{i=1}^\infty W_i\left(u(f(Z_i)) - \int_S u(f)\dd q\right),
\]
 and therefore is driven solely by the discrete component. The decision maker thus treats the true law as subject to two independent sources of uncertainty: how much probability concentrates on individual states, and which states carry it. Under this view, $\phi$ measures sensitivity to the concentration of mass on unknown states. Even though events of equal $q$-probability are treated symmetrically, large weights can fall on states where an act performs poorly. Because a concave $\phi$ weighs unfavorable realizations more heavily than equally likely favorable ones, it penalizes dispersion in the distribution, under $q$, of $u(f)$.

The next proposition characterizes when a species-sampling prior has full support.

\begin{proposition}\label{prop:support}
Let \(q\) be nonatomic and let \(\mu\) be the distribution of the random probability measure in \eqref{eq:randommeasure}. Then \(\mu\) has full \(q\)-support if and only if
\[
    \PP\left\{\sup_{i\geq 0}W_i<\varepsilon\right\}>0
    \qquad\text{for every }\varepsilon>0.
\]
If, in addition, \(q\) has full support, these conditions are equivalent to \(\operatorname{supp}(\mu)=\Delta(S)\).
\end{proposition}

 The condition requires that the decision maker regard it as possible that all the weights, including the weight placed on \(q\), are arbitrarily small. The proposition follows from \citet*{bissiri2014support}.

 The next section examines the behavioral implications of three main classes of priors: contamination models, bootstrap resampling schemes, and Dirichlet processes.
 
\section{Examples}\label{sec:examples}

\subsection{Contamination models}

An elementary special case of Theorem~\ref{thm:main} is obtained by setting $W_0 = 1-\varepsilon$, $W_1 = \varepsilon$, and $W_i = 0$ for all $i\ge 2$, where $\varepsilon\in[0,1]$ is a fixed parameter. The prior $\mu$ is then the distribution of
\[
    P = (1-\varepsilon)q + \varepsilon\delta_Z, \qquad Z \sim q,
\]
and \eqref{eq:rep} simplifies to a single integral with respect to $q$:
\begin{equation}\label{eq:contamination}
    V_\varepsilon(f) = \int_S \phi\!\left((1-\varepsilon)\int_S u(f)\dd q + \varepsilon\,u(f(s))\right)\dd q(s).
\end{equation}
The decision maker trusts the reference model $q$ up to a contamination weight $\varepsilon$, which is concentrated on a single unknown state drawn from $q$. Allowing $\varepsilon$ itself to be random yields an average of \eqref{eq:contamination} over the distribution of $\varepsilon$, capturing additional uncertainty about the severity of contamination.

The parameter $\varepsilon$ interpolates between expected utility and second-order expected utility under $q$. At $\varepsilon=0$, \eqref{eq:contamination} reduces to $\phi\bigl(\int_S u(f)\dd q\bigr)$, representing expected utility with utility index $u$. At $\varepsilon=1$, it becomes $\int_S \phi(u(f(s)))\dd q(s)$, representing second-order expected utility under $q$ with outer index $\phi$ \citep*{ergin2009,neilson2010}.

Contamination models of this type appear in both robust statistics \citep*{huber1964,berger1986} and decision theory under ambiguity \citep*{epstein1994,nishimura2006,chateauneuf2007,kopylov2015}. In the multiple-prior literature, $\varepsilon$-contamination replaces $q$ with the convex set $\mathcal{P}_\varepsilon = \{(1-\varepsilon)q + \varepsilon r : r\in\Delta(S)\}$. Since the worst-case contamination places unit mass on a state at which $u(f)$ is smallest, maxmin expected utility \citep*{gilboa1989} over $\mathcal{P}_\varepsilon$ evaluates each act by
\[
    (1-\varepsilon)\int_S u(f)\dd q + \varepsilon\inf_{s\in S} u(f(s)).
\]
The representation \eqref{eq:contamination} is a smooth counterpart of this criterion. Its prior is supported on the same extreme points $\{(1-\varepsilon)q+\varepsilon\delta_s : s\in S\}$, and \eqref{eq:contamination} averages the transformed expected utilities against $q$.

\subsection{Data-driven decision making and the bootstrap}

 Consider a decision maker who observes past realizations of the state. Even if she is unwilling to specify a parametric model for describing the distribution of the unknown data generating process, she can evaluate each available act retrospectively on the data.

 Formally, let $s_1,\ldots,s_n$ denote the observations and $q = \frac{1}{n}\sum_{i=1}^n \delta_{s_i}$ their empirical distribution. A natural criterion is to rank acts under their expected utility with respect to $q$:
\[
    \int_S u(f)\dd q = \frac{1}{n}\sum_{i=1}^n u(f(s_i)).
\]
 The difficulty with this approach is that the decision maker may doubt how faithfully the sample reflects future conditions, since the sample may be small, the observations dependent, or the environment shifting. Moreover, when many alternatives are compared, sample averages invite overfitting, biasing selection toward acts whose expected utility the sample happens to overstate. These concerns motivate the literature on \emph{distributionally robust} optimization, which typically evaluates each act under the least favorable distribution in a neighborhood of $q$.

 Consider, for instance, an investor comparing two portfolios with the same historical average utility. One portfolio has performed relatively uniformly over time, whereas the other owes much of its record to a handful of exceptionally profitable days. Even if the two have the same expected utility, the investor may distrust the second portfolio precisely because its estimated expected utility is highly sensitive to how often those few observations appear in the sample.

\paragraph{The bootstrap.}
 
 To assess this sensitivity, the decision maker can vary the frequencies of the observations and examine how the resulting estimates of expected utility fluctuate. Suppose the decision maker draws a new sample $Z_1,\ldots,Z_n$ of size $n$ from $q$ with replacement and forms its empirical distribution
\[
    P = \frac{1}{n}\sum_{j=1}^n \delta_{Z_j}.
\]
This resampling procedure is the \emph{bootstrap} \citep*{efron1979}, used in statistics to approximate the sampling distribution of a statistic. Within the smooth model, taking $\mu$ to be the distribution of $P$ turns the bootstrap into a prior with predictive probability $q$, ranking acts by
\[
    V(f) = \EE\!\left[\phi\!\left(\frac{1}{n}\sum_{j=1}^n u(f(Z_j))\right)\right].
\]
This evaluation takes the form \eqref{eq:rep} with $W_1=\cdots=W_n=1/n$ and all other weights, including $W_0$, equal to zero, applied here to the empirical distribution $q$.

\paragraph{The role of $\phi$.}
 Let $M_f = \int_S u(f)\dd P$ denote the resampled estimate of the expected utility of $f$. Under the bootstrap, its mean and variance are
\[
    \EE[M_f] = \int_S u(f)\dd q,
    \qquad
    \Var(M_f) = \frac{1}{n}\Var_q(u(f))
\]
(Proposition~\ref{it:resample-moments} in Appendix~\ref{app:examples}). When $\phi$ is affine, the model reduces to expected utility with respect to the empirical average. When $\phi$ is concave, the decision maker penalizes dispersion in $M_f$, which grows with the historical variance of utility and shrinks with sample size.

Returning to the two portfolios, let $f$ be the portfolio driven by a few exceptional days and $g$ the steadier one, and suppose the $q$-distribution of $u(f)$ is a mean-preserving spread of that of $u(g)$. Then $M_f$ is a mean-preserving spread of $M_g$, so every decision maker with concave $\phi$ weakly prefers $g$ to $f$ (Proposition~\ref{it:resample-spread}).

Write $\bar u_f = \int_S u(f)\dd q$. If $\phi$ is twice continuously differentiable with $\phi'>0$, the Arrow--Pratt approximation gives (Proposition~\ref{it:resample-approx})
\[
    \phi^{-1}(V(f))
    \simeq
    \bar u_f - \frac{1}{2n}\left(-\frac{\phi''(\bar u_f)}{\phi'(\bar u_f)}\right)\Var_q(u(f)).
\]
 For concave $\phi$, the discount from $\bar u_f$ in this approximation is proportional to the coefficient of absolute ambiguity aversion $-\phi''(\bar u_f)/\phi'(\bar u_f)$ and the empirical variance $\Var_q(u(f))$, and inversely proportional to the sample size $n$.

\subsection{Exchangeably weighted bootstraps}\label{sec:weighted-bootstrap}

The ordinary bootstrap admits an equivalent description as a random reweighting of the original observations. Letting $N_i$ denote the number of times index $i$ is drawn, we have
\[
    P = \sum_{i=1}^n \frac{N_i}{n}\delta_{s_i},
\]
where $(N_1,\ldots,N_n)$ is multinomial with parameters $n$ and $(1/n,\ldots,1/n)$ (Proposition~\ref{it:weights-counts}). In statistics, multinomial weights are chosen to match sampling variability. We view here the weight distribution as expressing the decision maker's beliefs about how representative the observations are of future conditions.   An investor may believe that nearly all historical days remain equally relevant, or suspect that only a random fraction of them reflect the conditions ahead, without having any reason to regard one observation as more reliable than another.

Keeping symmetry across observations without restricting the weights to be multinomial leads to more general random probability measures of the form
\[
    P = \sum_{i=1}^n B_i\delta_{s_i},
\]
where the nonnegative random weights $B_1,\ldots,B_n$ sum to one and are \emph{exchangeable}, i.e.\ for every permutation $\sigma$ of $\{1,\ldots,n\}$,
\[
    (B_1,\ldots,B_n) \eqd (B_{\sigma(1)},\ldots,B_{\sigma(n)}).
\]
 Exchangeability implies $\EE[B_i]=1/n$ for every $i$, so the resulting prior retains predictive probability $q$. Procedures of this kind are known in statistics as \emph{exchangeably weighted bootstraps} \citep*{praestgaard1993}.
 
 For distinct observations, exchangeably weighted bootstraps characterize probabilistic sophistication with respect to $q$ (a finite-sample analogue of Theorem~\ref{thm:main}).
 
\begin{theorem}\label{thm:bootstrap}
Let $q$ be the empirical distribution of $n$ distinct observations $s_1,\ldots,s_n$. Fix $u$ and $\phi$ as in \eqref{eq:smooth}. The following statements are equivalent.
\begin{enumerate}[label=\upshape(\roman*)]
    \item $\pref$ admits a smooth representation $(u,\phi,\mu)$ for some prior $\mu$ and is probabilistically sophisticated with respect to $q$.

    \item There are nonnegative, exchangeable random weights $B_1,\ldots,B_n$ with $\sum_{i=1}^n B_i = 1$ such that $\pref$ is represented by
    \begin{equation}\label{eq:bootstrap-rep}
        V(f) = \EE\!\left[\phi\!\left(\sum_{i=1}^n B_i\,u(f(s_i))\right)\right].
    \end{equation}
\end{enumerate}
\end{theorem}

As in Theorem~\ref{thm:main}, the characterization concerns the existence of a representation: any prior yielding probabilistic sophistication with respect to $q$ can be replaced by an exchangeably weighted bootstrap without altering the value of any act. Equivalently, every exchangeable weight vector is generated by drawing a random list of $n$ probabilities and assigning them to $s_1,\ldots,s_n$ via a uniform random permutation. The decision maker's beliefs about how mass is distributed across observations are unrestricted, provided all assignments of a given list to the observations are treated as equally likely. Three standard resampling schemes illustrate the range of \eqref{eq:bootstrap-rep}.

\paragraph{Leaving out observations.}
Suppose $n\geq 2$. If the decision maker suspects that one observation is unrepresentative without knowing which, discarding one observation uniformly at random and weighting the rest equally gives
\[
    V(f) = \frac{1}{n}\sum_{i=1}^n \phi\!\left(\frac{1}{n-1}\sum_{j\ne i} u(f(s_j))\right),
\]
the resampling scheme underlying the \emph{jackknife}. With concave $\phi$, the decision maker penalizes acts whose estimated expected utility changes upon the exclusion of a single observation. More generally, the decision maker may discard a fixed or random number of observations uniformly at random.

\paragraph{The $m$-out-of-$n$ bootstrap.}
Drawing $m$ observations $Z_1,\ldots,Z_m$ from $q$ with replacement gives
\[
    V(f) = \EE\!\left[\phi\!\left(\frac{1}{m}\sum_{j=1}^m u(f(Z_j))\right)\right],
\]
where each observation receives weight equal to its frequency in the draw divided by $m$, recovering the ordinary bootstrap at $m=n$.

 Allowing $m$ to differ from $n$ separates sample size from confidence in the empirical distribution. Indeed, for every event $A$,
\[
    \Var(P(A)) = \frac{q(A)(1-q(A))}{m}
\]
  (Proposition~\ref{it:resample-moments}). An investor with $n$ positively serially correlated daily returns, for instance, may have less information about the mean than $n$ independent observations would provide and may therefore choose $m < n$ to reflect a smaller effective sample size.
 
\paragraph{The Bayesian bootstrap.}
The preceding schemes assign positive probability to only finitely many weight vectors. Drawing the weights uniformly from the $(n-1)$-simplex,
\[
    (B_1,\ldots,B_n) \sim \operatorname{Dirichlet}(1,\ldots,1),
\]
yields the \emph{Bayesian bootstrap} \citep*{rubin1981}. The resulting prior has full $q$-support: if an event $A$ occurs once in $n>1$ observations, then $P(A)\sim\operatorname{Beta}(1,n-1)$, so every probability in $(0,1)$ lies in the support while the predictive probability remains $1/n$. For this reason, although the Bayesian and ordinary bootstraps yield nearly identical event variances for large $n$, namely $q(A)(1-q(A))/(n+1)$ versus $q(A)(1-q(A))/n$, they differ in support. The ordinary bootstrap places weight on only finitely many reweightings, whereas the Bayesian bootstrap has full $q$-support (Proposition~\ref{it:weights-bayes}).

\subsection{Bayesian nonparametrics and non-EU preferences}\label{sec:bnp}

 The Bayesian bootstrap is a special case of the \emph{Dirichlet process} $\mathrm{DP}(\alpha q)$, a class of species-sampling priors indexed by a \emph{base probability} $q \in \Delta(S)$ and a \emph{concentration parameter} $\alpha > 0$, corresponding to empirical $q$ and $\alpha = n$. Allowing $q$ to be an arbitrary probability measure and $\alpha > 0$ to vary independently yields a benchmark nonparametric prior built from finite-dimensional Dirichlet distributions.

 \paragraph{Construction.} Consider an unknown $k$-sided die whose face probabilities $(p_1,\ldots,p_k)$ are uncertain, and fix a strictly positive probability vector $(q_1,\ldots,q_k)$. The distribution $\operatorname{Dirichlet}(\alpha q_1,\ldots,\alpha q_k)$ is a prior over the $(k-1)$-simplex with density proportional to
\[
    \prod_{j=1}^k p_j^{\alpha q_j - 1}.
\]
Its mean is $(q_1,\ldots,q_k)$, while $\alpha$ governs how tightly the prior concentrates around that mean. When $\alpha$ is large, probability mass clusters near $(q_1,\ldots,q_k)$. When $\alpha$ is small, mass shifts toward the vertices of the simplex, reflecting the belief that a single face may carry most of the probability.

 A random probability measure $P$ is a Dirichlet process with base probability $q$ and concentration $\alpha$, i.e.\ $P \sim \mathrm{DP}(\alpha q)$, if for every finite measurable partition $A_1,\ldots,A_k$ of $S$, 
\begin{equation}\label{eq:dp-def}
    \bigl(P(A_1),\ldots,P(A_k)\bigr)
    \sim \operatorname{Dirichlet}\bigl(\alpha q(A_1),\ldots,\alpha q(A_k)\bigr),
\end{equation}
with the convention that $P(A_j)=0$ almost surely whenever $q(A_j)=0$. That such a random probability measure exists and is uniquely determined in distribution by \eqref{eq:dp-def} is shown in \citet*{ferguson1973}.

An explicit construction due to \citet*{sethuraman1994} places the Dirichlet process directly inside Theorem~\ref{thm:main}. Let $V_1,V_2,\ldots$ be i.i.d.\ $\operatorname{Beta}(1,\alpha)$ random variables, independent of an i.i.d.\ sequence $Z_1,Z_2,\ldots$ of $S$-valued random elements with distribution $q$, and define
\begin{equation}\label{eq:stick-breaking}
    W_1 = V_1,
    \qquad
    W_i = V_i\prod_{j=1}^{i-1}(1-V_j) \quad (i\ge 2).
\end{equation}
 Starting from a ``stick'' of unit length, $W_1$ breaks off a random fraction $V_1$, $W_2$ breaks off a fraction $V_2$ of the remainder $1-V_1$, and so on. The resulting weights sum to one almost surely. The random probability measure
\[
    P = \sum_{i=1}^\infty W_i\,\delta_{Z_i}
\]
then follows $\mathrm{DP}(\alpha q)$. This is a special case of \eqref{eq:randommeasure} with $W_0=0$, so every smooth preference with prior $\mathrm{DP}(\alpha q)$ is probabilistically sophisticated with respect to $q$.

Taking $V_j\sim\operatorname{Beta}(1-d,\alpha+jd)$ for $d\in[0,1)$ yields the broader class of Pitman--Yor processes \citep*{pitman1997}, which likewise fit \eqref{eq:randommeasure}.

 Although $W_0=0$ implies that every realization of $P\sim\mathrm{DP}(\alpha q)$ is discrete, \eqref{eq:dp-def} yields full $q$-support, so $\operatorname{supp}(\mathrm{DP}(\alpha q))=\Delta(\operatorname{supp}(q))$ \citep*[Theorem~4.15]{ghosal2017}; in particular, $\mathrm{DP}(\alpha q)$ has full support on $\Delta(S)$ whenever $q$ does.

 \paragraph{Behavioral implications.} The two primitives of the model play distinct roles. The base measure $q$ is the decision maker's predictive probability. The concentration parameter $\alpha$ governs perceived ambiguity through the dispersion of $\int_S u(f)\dd P$. For every act $f$ \citep*[Propositions~4.2 and~4.3]{ghosal2017},
\[
    \operatorname{Var}\!\left(\int_S u(f)\dd P\right)
    = \frac{1}{\alpha+1}\operatorname{Var}_q(u(f)).
\]
 Larger values of $\alpha$ drive this variance toward zero as $P$ concentrates around $q$, whereas smaller values raise it toward $\operatorname{Var}_q(u(f))$, the variance of $u(f(Z))$ under a single random point mass $\delta_Z$ with $Z\sim q$.

 For specific choices and limiting regimes of $(\alpha,\phi)$, the Dirichlet process smooth ambiguity model reduces to familiar decision criteria. Recall that for probabilities $\nu_1,\nu_2\in\Delta(S)$, the relative entropy is defined as 
 \[
    R(\nu_1\,\|\,\nu_2) = \int_S\log\left(\frac{\dd\nu_1}{\dd\nu_2}\right)\dd\nu_1
 \]
 if $\nu_1\ll\nu_2$, and $R(\nu_1\,\|\,\nu_2) = +\infty$ otherwise.

\begin{proposition}\label{prop:dp}
Fix a probability $q\in\Delta(S)$, and for each $\alpha>0$ let $P_\alpha\sim\mathrm{DP}(\alpha q)$.
\begin{enumerate}[label=\upshape(\roman*)]
    \item Fix $a\in\RR$ such that $u(X)\subseteq(a,\infty)$. For $\alpha>0$, let $\phi(t)=-(t-a)^{-\alpha}$. Then for every act $f$,
    \begin{equation}\label{eq:mkcr}
        \EE\!\left[\phi\!\left(\int_S u(f)\dd P_\alpha\right)\right]
        = -\exp\!\left(-\alpha\int_S \log\bigl(u(f(s))-a\bigr)\dd q(s)\right).
    \end{equation}

    \item Fix $\phi$ as in \eqref{eq:smooth}, independently of $\alpha$. For every act $f$, $\EE\bigl[\phi\bigl(\int_S u(f)\dd P_\alpha\bigr)\bigr]$ converges to $\phi\bigl(\int_S u(f)\dd q\bigr)$ as $\alpha\to\infty$, and to $\int_S \phi\bigl(u(f(s))\bigr)\dd q(s)$ as $\alpha\to 0$.

    \item Let $\phi_\lambda(t)=-e^{-\lambda t}$, with $\lambda>0$. For every act $f$, let
    \[
        C_{\alpha,\lambda}(f)=-\frac{1}{\lambda}\log\EE\bigl[\exp\bigl(-\lambda\int_S u(f)\dd P_\alpha\bigr)\bigr]
    \]
    denote the corresponding certainty equivalent, measured in utility. Then
    \begin{equation}\label{eq:forward_kl}
        \lim_{\alpha\to 0} C_{\alpha,\lambda}(f)
        = \inf_{p\in\Delta(S)}\left\{\int_S u(f)\dd p + \frac{1}{\lambda}R(p\,\|\,q)\right\}.
    \end{equation}
    For fixed $\theta>0$,
    \begin{equation}\label{eq:reverse_kl}
        \lim_{\alpha\to\infty} C_{\alpha,\alpha\theta}(f)
        = \inf_{\substack{p\in\Delta(S)\\ p\ll q}}\left\{\int_S u(f)\dd p + \frac{1}{\theta}R(q\,\|\,p)\right\}.
    \end{equation}
\end{enumerate}
\end{proposition}

Parts~(i) and~(ii) relate the Dirichlet process to expected utility and second-order expected utility. Part~(i) shows that for every $\alpha>0$, the functional in \eqref{eq:mkcr} represents the same preference as a second-order expected utility representation with a logarithmic transformation of $u$. The result follows from the Markov--Krein--Cifarelli--Regazzini identity for means of a Dirichlet process \citep*{cifarelli1990}. Part~(ii) recovers expected utility under $q$ as $\alpha\to\infty$ and second-order expected utility under $q$ as $\alpha\to 0$.

Part~(iii) shows that under exponential ambiguity aversion, the Dirichlet process yields two distinct variational preferences \citep*{maccheroni2006ambiguity}. As $\alpha\to 0$ with $\lambda$ fixed, $P_\alpha$ collapses to a single random point mass $\delta_Z$ with $Z\sim q$. The limit is the \emph{multiplier preference} \eqref{eq:forward_kl} of \citet*{hansen2001robust} and \citet*{strzalecki2011axiomatic}, which penalizes deviations from $q$ by forward relative entropy $R(p\,\|\,q)$. 

At the other extreme, letting $\alpha\to\infty$ with $\lambda=\alpha\theta$ balances vanishing prior dispersion against diverging aversion. The limit is the \emph{reverse-entropy} (or Burg-entropy) variational preference \eqref{eq:reverse_kl}, which reverses the arguments of relative entropy. The latter has found applications in distributionally robust optimization \citep*{wang2016,lam2019}.

\paragraph{Forward versus reverse entropy.}
 For the remainder of this subsection, suppose that $q$ is nonatomic. Although the criteria in \eqref{eq:forward_kl} and \eqref{eq:reverse_kl} may appear similar, they have quite distinct behavioral implications.

 First, whereas multiplier preferences satisfy Savage's Sure-Thing Principle \citep{strzalecki2011axiomatic}, reverse-entropy preferences violate it (Proposition~\ref{it:entropy-sure}). This follows from the following dual representation (Proposition~\ref{it:entropy-dual})
\begin{equation}\label{eq:reverse_dual}
    \inf_{\substack{p\in\Delta(S)\\ p\ll q}}\left\{\int_S u(f)\dd p + \frac{1}{\theta}R(q\,\|\,p)\right\}
    = \sup_{\eta \le m_f}\left\{\eta + \frac{1}{\theta} + \frac{1}{\theta}\int_S \log\bigl(\theta(u(f(s))-\eta)\bigr)\dd q(s)\right\},
\end{equation}
where $m_f=\operatorname{ess\,inf}_q(u(f))$. Because the optimal multiplier $\eta$ depends on the entire distribution of $u(f)$, payoffs on one event alter how payoffs on a disjoint event are weighed.

 Second, the two divergences reverse the cost of extreme probability distortions (Proposition~\ref{it:rare-cost}). Fix $\delta\in(0,1)$ and an event $E$ with $q(E)=\varepsilon\in(0,1)$. Under forward relative entropy $R(p\,\|\,q)$, setting $p(E)=0$ has minimum cost $-\log(1-\varepsilon)$, whereas the minimum cost of setting $p(E)=\delta$ diverges as $\varepsilon\downarrow 0$. Under reverse relative entropy $R(q\,\|\,p)$, the opposite holds: setting $p(E)=0$ has infinite cost, whereas one can assign $E$ probability at least $\delta$ at cost at most $-\log(1-\delta)$, uniformly in $\varepsilon$.

This asymmetry produces a sharp contrast for rare downside risk (Proposition~\ref{it:rare-loss}). Consider an act $f_\varepsilon$ yielding utility $a$ with $q$-probability $1-\varepsilon$ and utility $a-d$ ($d>0$) with $q$-probability $\varepsilon$. As $\varepsilon\downarrow 0$, the multiplier certainty equivalent \eqref{eq:forward_kl} converges continuously to $a$. Under reverse entropy \eqref{eq:reverse_kl}, by contrast, the certainty equivalent converges to $a$ only when $d\le 1/\theta$. Whenever $d>1/\theta$, the minimizing probability of the downside event converges to $1-1/(\theta d)>0$, and \eqref{eq:reverse_dual} converges to
\[
    a - d + \frac{1+\log(\theta d)}{\theta} < a.
\]
Rare upside gains of vanishing probability have vanishing value under \eqref{eq:reverse_kl} (Proposition~\ref{it:rare-gain}), whereas any sufficiently severe loss ($d>1/\theta$) lowers the certainty equivalent discontinuously as soon as it receives positive $q$-probability.

\clearpage
\appendix

\begin{center}
    {\bf \large Appendix}
\end{center}
\medskip

\section{Proof of Theorem~\ref{thm:main}}\label{app:main}

We begin by showing that (ii) implies (i). Let $P$ be the random probability measure in
\eqref{eq:randommeasure} and let $\mu$ be its distribution.
For each realization of the weights and the draws, $P$ is a probability measure, being a countable mixture of $q$ and the point masses $\delta_{Z_j}$. For each event $A$,
\[
    P(A)=W_0q(A)+\sum_{j=1}^\infty W_j\one_A(Z_j)
\]
is measurable, being the limit of measurable partial sums.
Since the evaluation maps generate the Borel $\sigma$-algebra
of $\Delta(S)$, $P$ is measurable.

Fix an act $f$. By construction,
\[
    \int_S u(f)\dd P
    =W_0\int_S u(f)\dd q
       +\sum_{j=1}^\infty W_j u(f(Z_j)).
\]
Applying $\phi$ to both sides and taking
expectations gives
\[
    V(f)=\int_{\Delta(S)}
    \phi\left(\int_S u(f)\dd p\right)\dd\mu(p).
\]
Thus $(u,\phi,\mu)$ is a smooth representation of $\pref$.

To establish probabilistic sophistication with respect to $q$, let $f,g\in\F$ satisfy $q_f=q_g$ and put $C=f(S)\cup g(S)$. For every $x\in C$,
\[
    P_f(x)=W_0q_f(x)+\sum_{j=1}^\infty W_j\one_{\{f(Z_j)=x\}}.
\]
The random variables $f(Z_1),f(Z_2),\ldots$ are independent draws from $q_f$, independently of the weights. The same holds for $g$. Hence the vectors $(P_f(x))_{x\in C}$ and $(P_g(x))_{x\in C}$ have the same distribution. It follows that
\[
    V(f)=\EE\left[\phi\left(\sum_{x\in C}u(x)P_f(x)\right)\right]
        =\EE\left[\phi\left(\sum_{x\in C}u(x)P_g(x)\right)\right]=V(g),
\]
as desired.

\medskip

We now show that (i) implies (ii). The argument parallels the proof of Kallenberg's representation theorem for symmetrically distributed random measures \citep*{kallenberg1975}. We draw on both proofs of Theorem~1.25 in \citet*{kallenberg2005}. We treat the atoms and the nonatomic part separately, as in the first proof, and use a variance calculation for the nonatomic part, as in the second.

There is one important difference. In Kallenberg's theorem, whenever a measurable map $T\colon S\to S$ preserves $q$, the random measures $P\circ T^{-1}$ and $P$ have the same distribution. Here probabilistic sophistication with respect to $q$ gives us
\[
                        V(f\circ T)=V(f)
\]
for every act $f$, since $q_{f\circ T}=q_f$. This equality suffices. We need only show that replacing the original prior by the law of the random measure in \eqref{eq:randommeasure} leaves the value of every act unchanged.

Fix a prior $\mu$ as in (i) and an act $f$.

\paragraph{The weights.}
An atom of $p\in\Delta(S)$ is a state $s$ with $p(\{s\})>0$. For $j\geq 1$, let $\rho_j(p)$ be the $j$th largest atom mass of $p$, counting ties with multiplicity and setting $\rho_j(p)=0$ if $p$ has fewer than $j$ atoms. Let $\rho_0(p)=1-\sum_{j\ge1}\rho_j(p)$ be the mass of the nonatomic part of $p$.

By \citet*[Lemma~1.6]{kallenberg2017}, every $p\in\Delta(S)$
admits a decomposition
\[
    p=\nu_p+\sum_{k=1}^{N(p)} b_k(p)\delta_{s_k(p)},
\]
where $\nu_p$ is a nonatomic measure, $N(p)\in\{0,1,\ldots,\infty\}$
is the number of atoms of $p$, and the $s_k(p)$ are distinct
states with masses $b_k(p)>0$. The decomposition is unique up to
the order of the atoms. Moreover, $\nu_p$, $N(p)$, and each
pair $(b_k(p),s_k(p))$ can be chosen to be measurable functions
of $p$.

The enumeration provided by the lemma need not be in decreasing
order of mass. To see that ordering the masses preserves
measurability, set $b_k(p)=0$ whenever $k>N(p)$. For every
$j\geq 1$ and $a\geq 0$,
\[
    \rho_j(p)>a
    \quad\Longleftrightarrow\quad
    \sum_{k=1}^{\infty}\mathbf{1}_{\{b_k(p)>a\}}\geq j.
\]
Indeed, the $j$-th largest mass exceeds $a$ if and only if at
least $j$ atoms have mass exceeding $a$. Since each $b_k$ is
measurable, so is the sum on the right-hand side. It follows
that each function $\rho_j\colon\Delta(S)\to[0,1]$ is measurable for $j\geq 1$. The same holds for $\rho_0$ by its definition.

\paragraph{Random transformations.}
A random transformation of $S$ is a function $T\colon\Omega\times S\to S$ measurable with respect to $\Sigma\otimes\mathcal B(S)$ and $\mathcal B(S)$. For every $\omega\in\Omega$ we write $T_\omega$ for the measurable function from $S$ to $S$ given by $T_\omega(s)=T(\omega,s)$. For every $s\in S$ we write $T(s)$ for the random element $\omega\mapsto T_\omega(s)$.

\begin{lemma}\label{lem:maps}
There exists a sequence of random transformations $T^n$ of $S$ with the following properties.
\begin{lemmaenum}
\item For every $\omega\in\Omega$, $T^n_\omega$ preserves $q$, that is, $q\circ(T^n_\omega)^{-1}=q$.
\item For every $s\in S$, $T^n(s)$ has distribution $q$.
\item For any distinct states $s^1,\ldots,s^m$, there exists $n_0$ such that, for every $n\ge n_0$, the random elements $T^n(s^1),\ldots,T^n(s^m)$ are independent with common law $q$.
\end{lemmaenum}
\end{lemma}
\begin{proof}
 Let $\mathcal C=\{0,1\}^{\mathbb N}$ be the Cantor space endowed with the product topology, and let $\lambda$ be the probability measure under which the coordinates are independent fair coin tosses. For every finite string $a=(a_1,\ldots,a_k)$ of zeros and ones, let
\[
    C_a=\{s\in\mathcal C:(s_1,\ldots,s_k)=a\}.
\]
 Each cylinder $C_a$ of length $k$ has probability $1/2^k$. The cylinders form a countable basis for the topology of $\mathcal C$. Together with the empty set and $\mathcal C$, they form a $\pi$-system generating its Borel $\sigma$-algebra.

 We first show that it suffices to prove the lemma for $S=\mathcal C$ and $q=\lambda$. By the isomorphism theorem for measures \citep*[Theorem~17.41]{kechris1995}, every standard Borel space endowed with a nonatomic probability measure is isomorphic, by a measure-preserving Borel bijection, to the unit interval endowed with Lebesgue measure. Consequently, any two such probability spaces are isomorphic. Since $S$ and $\mathcal C$ are Polish, both are standard Borel spaces. The probability $q$ is nonatomic by assumption, and $\lambda$ is nonatomic since every singleton is contained in cylinders of arbitrarily small probability. Hence there exists a bijection
\[
                   h\colon S\to\mathcal C
\]
 such that both $h$ and $h^{-1}$ are Borel measurable and
\[
                   q\circ h^{-1}=\lambda.
\]
 In particular, for every Borel set $A\subseteq S$, the set $h(A)$ is Borel and $\lambda(h(A))=q(A)$.

 Suppose we have established the lemma for the Cantor space, and let $R^n\colon\Omega\times\mathcal C\to\mathcal C$ be random transformations satisfying (i)--(iii) with respect to $\lambda$. Define
\[
    T^n_\omega(s)=h^{-1}\big(R^n_\omega(h(s))\big),
    \qquad (\omega,s)\in\Omega\times S.
\]
The map $T^n$ is jointly measurable, being the composition
of the measurable maps
\[
    (\omega,s)\longmapsto(\omega,h(s)),
    \qquad R^n,\qquad h^{-1}.
\]

To verify (i), fix $\omega\in\Omega$. For every Borel set
$A\subseteq S$,
\begin{align*}
    q\big((T^n_\omega)^{-1}(A)\big)
    =q\big(h^{-1}((R^n_\omega)^{-1}(h(A)))\big)
    =\lambda\big((R^n_\omega)^{-1}(h(A))\big)
    =\lambda(h(A)) 
    =q(A).
\end{align*}
The third equality follows from (i) for $R^n$.

To verify (ii), fix $s\in S$. By (ii) for $R^n$, the random
element $R^n(h(s))$ has law $\lambda$. Hence
\[
    \PP\{T^n(s)\in A\}
    =\PP\{R^n(h(s))\in h(A)\}
    =\lambda(h(A))=q(A).
\]

Finally, if $s^1,\ldots,s^m$ are distinct states, then
$h(s^1),\ldots,h(s^m)$ are distinct because $h$ is injective.
By (iii) for $R^n$, the random elements
\[
          R^n(h(s^1)),\ldots,R^n(h(s^m))
\]
are independent for all sufficiently large $n$. Applying the
measurable function $h^{-1}$ to each of them preserves
independence. This proves (iii).

We may therefore assume throughout the remainder of the proof
that $S=\mathcal C$ and $q=\lambda$.

\medskip

For $s,t\in\mathcal C$, define $s\oplus t$ coordinatewise by
\[
    (s\oplus t)_i=
    \begin{cases}
        s_i   & \text{if }t_i=0,\\
        1-s_i & \text{if }t_i=1.
    \end{cases}
\]

 For each fixed $t\in\mathcal C$, the map $s\mapsto s\oplus t$ preserves $\lambda$. Indeed, the inverse image of a cylinder $C_a$ of length $k$ is another cylinder of length $k$. For each $i\le k$, we must have $s_i=a_i$ if $t_i=0$ and $s_i=1-a_i$ if $t_i=1$. Thus
\[
    \lambda\{s:s\oplus t\in C_a\}
    =\frac{1}{2^k}=\lambda(C_a).
\]
 Since the cylinders determine a probability measure,
\begin{equation}\label{eq:flip}
    \lambda\{s:s\oplus t\in B\}=\lambda(B)
    \qquad\text{for every Borel }B\subseteq\mathcal C.
\end{equation}

For each $n\ge1$, let $\mathcal D_n$ be the partition of
$\mathcal C$ into the $2^n$ cylinders of length $n$. Define
the continuous map $c_n\colon\mathcal C\to\mathcal C$ by
\[
            c_n(s)=(s_{n+1},s_{n+2},\ldots).
\]

Conditional on any cell $D\in\mathcal D_n$, the remaining
coordinates are still independent fair coin tosses. This
follows from the independence of the coordinates under
$\lambda$, since membership in $D$ depends only on the first
$n$ coordinates. Consequently,
\begin{equation}\label{eq:code}
    \lambda\big(D\cap c_n^{-1}(B)\big)
    =\lambda(D)\lambda(B)
    \qquad\text{for every Borel }B\subseteq\mathcal C.
\end{equation}

 Let $\{U_{n,D} : n \in \mathbb{N}, D \in \mathcal{D}_n\}$ be i.i.d.\ with distribution $\lambda$, and define
\[
    T^n_\omega(s)=c_n(s)\oplus U_{n,D}(\omega)
    \qquad\text{if }s\in D.
\]
 Since $c_n$ and $\oplus$ are continuous and each $U_{n,D}$ is measurable, the restriction of $T^n$ to $\Omega\times D$ is measurable for each $D\in\mathcal D_n$. Since the partition is finite and its cells are Borel, $T^n$ is jointly measurable.

\emph{Part (i).}
Fix $\omega\in\Omega$. For every Borel set
$A\subseteq\mathcal C$ and every $D\in\mathcal D_n$,
\begin{align*}
    \lambda\big(D\cap(T^n_\omega)^{-1}(A)\big)
    &=\lambda\{s\in D:
          c_n(s)\oplus U_{n,D}(\omega)\in A\}\\
    &=\lambda(D)\lambda\{r\in\mathcal C:
          r\oplus U_{n,D}(\omega)\in A\}\\
    &=\lambda(D)\lambda(A).
\end{align*}
The second equality follows from \eqref{eq:code} and the
third from \eqref{eq:flip}. Summing over the cells of
$\mathcal D_n$ gives
\[
    \lambda\big((T^n_\omega)^{-1}(A)\big)
    =\sum_{D\in\mathcal D_n}\lambda(D)\lambda(A)
    =\lambda(A).
\]

\emph{Part (ii).}
Fix $s\in\mathcal C$ and let $D$ be the cell of $\mathcal D_n$
containing $s$. The sequence $c_n(s)$ is now fixed, while
$U_{n,D}$ has law $\lambda$. By commutativity of $\oplus$
and \eqref{eq:flip}, for every Borel set $A\subseteq\mathcal C$,
\begin{align*}
    \PP\{T^n(s)\in A\}
    &=\PP\{U_{n,D}\oplus c_n(s)\in A\}\\
    &=\lambda\{r\in\mathcal C:r\oplus c_n(s)\in A\}\\
    &=\lambda(A).
\end{align*}

\emph{Part (iii).}
Let $s^1,\ldots,s^m$ be distinct states. If $m=1$, the claim
follows from (ii). Otherwise, for each pair $i\ne j$, choose
a coordinate at which $s^i$ and $s^j$ differ. Let $n_0$ be
the largest of these finitely many coordinates.

For every $n\ge n_0$, the first $n$ coordinates of the states
$s^1,\ldots,s^m$ are pairwise distinct. Hence these states
belong to distinct cells $D_1,\ldots,D_m$ of $\mathcal D_n$.
Their images are
\[
    T^n(s^1)=c_n(s^1)\oplus U_{n,D_1},\quad\ldots,\quad
    T^n(s^m)=c_n(s^m)\oplus U_{n,D_m}.
\]
Since the sequences $c_n(s^1),\ldots,c_n(s^m)$ are fixed
and the random elements $U_{n,D_1},\ldots,U_{n,D_m}$ are
independent, the images are independent. Each has law
$\lambda$ by (ii).
\end{proof}

\paragraph{Image measures.}
For a finite Borel measure $p$ on $S$, write $p\circ(T^n)^{-1}$ for the random measure whose value at $\omega$ is $p\circ(T^n_\omega)^{-1}$. Thus for every event $A$,
\[
  \big[(p\circ(T^n)^{-1})(A)\big](\omega)
    =p\big((T^n_\omega)^{-1}(A)\big)=\int_S\one_A(T^n_\omega(s))\dd p(s).
\]

We verify that
\begin{equation}\label{eq:meas}
              (\omega,p)\longmapsto p\circ(T^n_\omega)^{-1}
\end{equation}
is measurable from $\Omega\times\Delta(S)$, endowed with $\Sigma\otimes\mathcal B(\Delta(S))$, to $\Delta(S)$. It suffices to check measurability after evaluation at each $A$. For a measurable rectangle $E=D\times B$ in $\Omega\times S$, with $D\in\Sigma$ and $B\in\mathcal B(S)$, the function
\[
         (\omega,p)\longmapsto \int_S\one_E(\omega,s)\dd p(s)
                            =\one_D(\omega)p(B)
\]
is measurable. The class of sets $E$ for which the integral is measurable contains the whole space and is closed under complements and countable disjoint unions by countable additivity. The $\pi$--$\lambda$ theorem extends the conclusion to all sets in $\Sigma\otimes\mathcal B(S)$. Applying it to $E=\{(\omega,s):T^n_\omega(s)\in A\}$ proves \eqref{eq:meas}.

\paragraph{Step 1.}
 Since $f$ takes finitely many values, $u(f)$ is bounded and the closed interval
\[
                        I=[\min_S u(f),\max_S u(f)]
\]
 is contained in $u(X)$. In particular, $\phi$ is bounded and uniformly continuous on $I$.

Fix $p\in\Delta(S)$ and set $w_j=\rho_j(p)$ for $j\geq 0$. Write
\[
             p=\nu+\sum_{j\ge1}w_j\delta_{s^j},
              \qquad w_0=\nu(S)=1-\sum_{j\ge1}w_j,
\]
where the $s^j$ are the distinct atoms of $p$ in decreasing order of mass, with ties broken arbitrarily, and $\nu$ is the restriction of $p$ to their complement. We omit terms of zero weight if there are finitely many atoms. For every $n$,
\begin{equation}\label{eq:fixed}
 \int_S u(f)\dd\big(p\circ(T^n)^{-1}\big)
  =\int_S u(f(T^n(s)))\dd\nu(s)
                 +\sum_{j\ge1}w_j u(f(T^n(s^j))).
\end{equation}

We claim that
\begin{equation}\label{eq:diffuse}
            \int_S u(f(T^n(s)))\dd\nu(s)
                       \longrightarrow w_0 \int_S u(f)\dd q \quad\text{in }L^2(\PP).
\end{equation}

 Put $X_n(s)=u(f(T^n(s))) - \int_S u(f)\dd q$. By Fubini's theorem,
\begin{align*}
    \EE\left[\left(\int_S X_n(s)\dd\nu(s)\right)^2\right]
    &= \EE\left[ \int_{S\times S}
    X_n(s)X_n(t)\dd(\nu\otimes\nu)(s,t) \right]\\
    &= \int_{S\times S} \EE[X_n(s)X_n(t)]\dd(\nu\otimes\nu)(s,t).
\end{align*}
 For any two distinct states $s$ and $t$, the random variables $X_n(s)$ and $X_n(t)$ have mean zero. Moreover, they are independent for all sufficiently large $n$ (Lemma~\ref{lem:maps}(ii)--(iii)). Hence, as $n \to \infty$, $\EE[X_n(s)X_n(t)]$ converges to zero for all $s \neq t$. Since $\nu$ is nonatomic, the diagonal $\{(s,t) \in S^2: s = t\}$ has $(\nu\otimes\nu)$-measure zero. The integrands are uniformly bounded, so \eqref{eq:diffuse} follows by dominated convergence.

\paragraph{Step 2.}

 The preceding argument breaks down in the presence of atoms, since the diagonal has $(p\otimes p)$-measure $\sum_{j\geq 1}w_j^2$. To deal with the atomic part of $p$, we use the full force of Lemma~\ref{lem:maps}(iii). Given any finite collection $s^1,\ldots,s^m$ of distinct atoms, the random states $T^n(s^1),\ldots,T^n(s^m)$ are i.i.d.\ with distribution $q$ for all sufficiently large $n$. The difficulty is that $p$ may have infinitely many atoms.

Let $Z_1,Z_2,\ldots$ be independent draws from $q$. We claim that
\begin{equation}\label{eq:fixedlimit}
    \EE\!\left[\phi\left(
        \int_S u(f)\dd\big(p\circ(T^n)^{-1}\big)
    \right)\right]
    \longrightarrow
    \EE\!\left[\phi\left(
        w_0\bar u_f+\sum_{j\geq 1}w_j u(f(Z_j))
    \right)\right].
\end{equation}
 
 If $p$ has only finitely many atoms, possibly none, extend the list of their locations to an infinite sequence of distinct states by assigning weight zero to each additional state. This is possible since $q$ is nonatomic.

 For each $m\geq 1$, Lemma~\ref{lem:maps}(iii) gives an integer $N_m$ such that
\[
    \big(T^n(s^1),\ldots,T^n(s^m)\big)
    \eqd (Z_1,\ldots,Z_m)
    \qquad\text{for every }n\geq N_m.
\]
 We may take the sequence $(N_m)$ to be strictly increasing. For every $n \geq N_1$, let
\[
    k_n=\max\{m\geq 1:N_m\leq n\}.
\]
 By construction, $k_n\to\infty$ and
\begin{equation}\label{eq:truncated}
    \sum_{j=1}^{k_n}w_j u(f(T^n(s^j)))
    \eqd
    \sum_{j=1}^{k_n}w_j u(f(Z_j)).
\end{equation}
Since $u(f)$ is bounded, the right-hand side converges almost
surely to $\sum_{j\geq 1}w_j u(f(Z_j))$. The sum on the left
thus converges in distribution to the same limit. Moreover,
the contribution of the omitted atoms
satisfies
\[
    \left|\sum_{j > k_n}w_j u(f(T^n(s^j)))\right| \leq \max_S|u(f)|\sum_{j>k_n}w_j \longrightarrow 0.
\]
It follows that
\[
    \sum_{j\geq 1}w_j u(f(T^n(s^j)))
    \xrightarrow{d}
    \sum_{j\geq 1}w_j u(f(Z_j)).
\]
 We can combine this with \eqref{eq:fixed} and \eqref{eq:diffuse}. Convergence with respect to $L^2(\mathbb{P})$ in \eqref{eq:diffuse} implies convergence in probability. Hence, by Slutsky's theorem, we conclude
\[
    \int_S u(f)\dd\big(p\circ(T^n)^{-1}\big)
    \xrightarrow{d}
    w_0\int_S u(f)\dd q +\sum_{j\geq 1}w_j u(f(Z_j)).
\]
Since $\phi$ is continuous and bounded on $I$, this proves
\eqref{eq:fixedlimit}.

\paragraph{Step 3.}
 For the act $f$ fixed in Step~1, write
\[
           \Phi_f(p)=\phi\left(\int_S u(f)\dd p\right).
\]
 Since $f$ has finite range, its expected utility is a finite linear combination of evaluations of $p$. Hence $\Phi_f$ is measurable and there exists $M > 0$ such that $|\Phi_f| \leq M$.

 Fix $n$. For every $\omega\in\Omega$, $f\circ T^n_\omega$ is an act. Moreover, for every $x\in X$, Lemma~\ref{lem:maps}(i) gives
\begin{align*}
 q_{f\circ T^n_\omega}(x)
    &=q\big((T^n_\omega)^{-1}(f^{-1}(\{x\}))\big)\\
    &=q(f^{-1}(\{x\}))=q_f(x).
\end{align*}
By probabilistic sophistication with respect to $q$, the decision maker is indifferent between $f\circ T^n_\omega$ and $f$. Thus
\begin{align*}
 V(f)&=V(f\circ T^n_\omega)\\
 &=\int_{\Delta(S)}
      \phi\left(\int_S u(f(T^n_\omega(s)))\dd p(s)\right)\dd\mu(p)\\
 &=\int_{\Delta(S)}\Phi_f\big(p\circ(T^n_\omega)^{-1}\big)\dd\mu(p).
\end{align*}

This equality holds for every $\omega$. Integrating both sides with respect to $\PP$ and applying Fubini's theorem, we obtain
\begin{align*}
 V(f)
 &=\int_\Omega\int_{\Delta(S)}
       \Phi_f\big(p\circ(T^n_\omega)^{-1}\big)\dd\mu(p)\dd\PP(\omega)\\
 &=\int_{\Delta(S)}\int_\Omega
       \Phi_f\big(p\circ(T^n_\omega)^{-1}\big)\dd\PP(\omega)\dd\mu(p)\\
 &=\int_{\Delta(S)}
       \EE\!\left[\Phi_f\big(p\circ(T^n)^{-1}\big)\right]\dd\mu(p).
\end{align*}
The application of Fubini's theorem is justified by the joint measurability established in \eqref{eq:meas} and the boundedness of $\Phi_f$.

By Step~2, for every $p\in\Delta(S)$,
\[
 \EE\!\left[\Phi_f\big(p\circ(T^n)^{-1}\big)\right]
 \longrightarrow
 \EE\!\left[\phi\left(\rho_0(p)\int_S u(f)\dd q+\sum_{j\ge1}\rho_j(p)u(f(Z_j))\right)\right].
\]
The index at which the first $m$ atoms have independent images may depend on $p$. The bound $M$, however, is independent of both $p$ and $n$. Hence, by dominated convergence,
\[
 V(f)=\int_{\Delta(S)}
 \EE\!\left[\phi\left(\rho_0(p)\int_S u(f)\dd q+\sum_{j\ge1}\rho_j(p)u(f(Z_j))\right)\right]\dd\mu(p).
\]

Finally, choose $P,Z_1,Z_2,\ldots$ jointly with law $\mu\otimes q^{\otimes\mathbb N}$. This is possible on $(\Omega,\Sigma,\PP)$ since we are prescribing a joint law on a countable product of Polish spaces. Set $W_j=\rho_j(P)$ for every $j\ge0$. By independence, the preceding expression is equal to
\[
 V(f)=\EE\!\left[\phi\left(
            W_0\int_S u(f)\dd q+\sum_{j\ge1}W_j u(f(Z_j))
                      \right)\right].
\]
The act $f$ was arbitrary. Since the weights depend only on $P$, the same weights and draws give the desired representation for every act.\hfill$\square$

\section{Proof of Proposition~\ref{prop:support}}\label{app:support}

The proposition adapts the weak support criterion of \citet*[Theorem~2]{bissiri2014support} to full $q$-support. We first relate the two notions of support in Section~\ref{sec:setup}. Let $P$ have law $\mu$ and predictive probability $q$, and write $K=\operatorname{supp}(q)$. Since $\EE[P(K^c)]=0$, we have $P(K)=1$ almost surely. As $\Delta(K)$ is weakly closed, $\operatorname{supp}(\mu)\subseteq\Delta(K)$.

Suppose $\mu$ has full $q$-support. Fix a compatible metric on $S$. It suffices to show that every finitely supported probability $p=\sum_{i=1}^k x_i\delta_{s_i}$ on $K$ belongs to $\operatorname{supp}(\mu)$, since such probabilities are weakly dense in $\Delta(K)$. Take distinct $s_i$, and choose disjoint open balls $U_i$ of radius at most $\varepsilon$ about them. Each $U_i$ has positive $q$-probability. By full $q$-support, with positive probability
\[
             \sum_{i=1}^k|P(U_i)-x_i|<\varepsilon.
\]
Indeed, use the partition consisting of the balls and their complement, giving the complement target mass zero. If the complement is $q$-null, join it to the first ball, since it is then $P$-null almost surely. On the displayed event, the mass outside the balls is at most $\varepsilon$. Thus for every function $g$ bounded by one in absolute value with Lipschitz constant at most one,
\[
   \left|\int_S g\dd P-\int_S g\dd p\right|
   \le \varepsilon+\sum_{i=1}^k|P(U_i)-x_i|+
                       P\left(S\setminus\bigcup_i U_i\right)
   \le 3\varepsilon .
\]
Since the bounded Lipschitz metric induces the weak topology, every weak neighborhood of $p$ has positive probability.

Now suppose $P$ has the form \eqref{eq:randommeasure} and $q$ is nonatomic. By \citet*[Theorem~2, parts~(i) and~(iii)]{bissiri2014support}, $\operatorname{supp}(\mu)=\Delta(K)$ if and only if the weight condition in the proposition holds. To see the equivalence with their formulation, observe that
\[
   \left\{\sup_{j\ge0}W_j<\varepsilon\right\}
    =\bigcup_{m\ge1}
       \left\{\max_{1\le j\le m}W_j<\varepsilon,\quad
                       \sum_{j=1}^m W_j>1-\varepsilon\right\}.
\]
Indeed, the unassigned mass $1-\sum_{j=1}^mW_j$ includes $W_0$ and decreases to $W_0$. The union has positive probability precisely when one of its members does. Since full $q$-support implies $\operatorname{supp}(\mu)=\Delta(K)$, the weight condition is necessary.

Conversely, suppose the weight condition holds. Fix a partition $A_1,\ldots,A_k$ with $q(A_i)>0$ for every $i$. Partition $[0,1]$ into intervals $I_i$ of lengths $q(A_i)$. Let $Q$ have representation \eqref{eq:randommeasure} with the same law of the weights and uniform base probability on $[0,1]$. Then
\[
                 (P(A_i))_{i=1}^k\eqd (Q(I_i))_{i=1}^k.
\]
Conditional on the weights, the fixed contributions are $W_0q(A_i)$ in both cases, and each remaining weight is assigned independently to cell $i$ with probability $q(A_i)$.

By the same theorem the law of $Q$ has full weak support on $\Delta([0,1])$. Given any probability vector $(x_1,\ldots,x_k)$, choose $t_i$ in the interior of $I_i$. At $\sum_i x_i\delta_{t_i}$ the map $p\mapsto(p(I_i))_{i=1}^k$ is continuous, since every interval boundary has mass zero. Hence the inverse image of any neighborhood of $(x_1,\ldots,x_k)$ contains a weak neighborhood of that measure. The displayed equality in distribution proves full $q$-support. When $K=S$, the weak support condition is precisely $\operatorname{supp}(\mu)=\Delta(S)$.\hfill$\square$

\section{Proof of Theorem~\ref{thm:bootstrap}}\label{app:bootstrap}

Suppose first that (ii) holds. Let $\mu$ be the distribution of $P=\sum_{i=1}^n B_i\delta_{s_i}$. For every event $A$, $P(A)$ is the sum of those $B_i$ for which $s_i\in A$, so $P$ is measurable. Since $\int_S u(f)\dd P=\sum_{i=1}^nB_i u(f(s_i))$, this gives a smooth representation with the stipulated $u$ and $\phi$.

If $q_f=q_g$, each consequence occurs equally often in the lists $(f(s_i))_{i=1}^n$ and $(g(s_i))_{i=1}^n$. Thus, there exists a permutation $\sigma$ of $\{1,\ldots,n\}$ such that $g(s_i)=f(s_{\sigma(i)})$ for all $i$. Thus
\[
  \sum_{i=1}^n B_i u(g(s_i))
   =\sum_{j=1}^n B_{\sigma^{-1}(j)}u(f(s_j))
    \eqd \sum_{j=1}^n B_j u(f(s_j)),
\]
where the equality in distribution follows from exchangeability. Applying $\phi$ and taking expectations gives $V(g)=V(f)$. This proves (i).

Conversely, suppose (i) holds and let $P$ have law $\mu$. We first show that $P$ assigns probability one to $\{s_1,\ldots,s_n\}$ almost surely. Let $A$ be the complement of this set and take $x,y\in X$ with $u(x)>u(y)$. Let $f$ be the act paying $x$ on $A$ and $y$ elsewhere. Then $f$ has the same $q$-distribution as the constant act $y$. Its expected utility under $P$ is
\[
                u(y)+\big(u(x)-u(y)\big)P(A).
\]
If $P(A)>0$ with positive probability, strict monotonicity of $\phi$ would make $f$ strictly preferred to $y$. A contradiction. Hence $P(A)=0$ almost surely.

Write $W_i=P(\{s_i\})$. Since the $s_i$ are distinct, the $W_i$ sum to one almost surely. Fix any permutation $\sigma$ of $\{1,\ldots,n\}$. Given an act $f$, the act paying $f(s_{\sigma(i)})$ at $s_i$ and agreeing with $f$ outside $\{s_1,\ldots,s_n\}$ induces the distribution $q_f$. By probabilistic sophistication with respect to $q$,
\[
   V(f)=\EE\left[\phi\left(\sum_{i=1}^n W_i u(f(s_{\sigma(i)}))\right)\right]
       =\EE\left[\phi\left(\sum_{j=1}^n W_{\sigma^{-1}(j)} u(f(s_j))\right)\right].
\]
The second equality just collects the weight assigned to each $s_j$.

 Replacing $(W_1,\ldots,W_n)$ by a copy with the same distribution if necessary, take a uniformly distributed permutation $\Pi$ independent of $(W_1,\ldots,W_n)$ and define
\[
    B_j = W_{\Pi^{-1}(j)}.
\]

We claim that $(B_1,\ldots,B_n)$ is exchangeable. Fix a permutation $\tau$ of $\{1,\ldots,n\}$ and write $W=(W_1,\ldots,W_n)$. Because $\sigma\mapsto\sigma^{-1}$ and $\sigma\mapsto\sigma^{-1}\circ\tau$ are bijections on the set of permutations of $\{1,\ldots,n\}$, both $\Pi^{-1}$ and $\Pi^{-1}\circ\tau$ are uniformly distributed, and hence $\Pi^{-1}\circ\tau \eqd \Pi^{-1}$. Since $\Pi$ is independent of $W$, both $\Pi^{-1}$ and $\Pi^{-1}\circ\tau$ are independent of $W$, so $(W,\Pi^{-1}\circ\tau) \eqd (W,\Pi^{-1})$. Applying the map $\bigl((w_1,\ldots,w_n),\sigma\bigr)\mapsto (w_{\sigma(1)},\ldots,w_{\sigma(n)})$ to both pairs yields
\begin{align*}
    (B_{\tau(1)},\ldots,B_{\tau(n)})
    &= \bigl(W_{(\Pi^{-1}\circ\tau)(1)},\ldots,W_{(\Pi^{-1}\circ\tau)(n)}\bigr) \\
    &\eqd \bigl(W_{\Pi^{-1}(1)},\ldots,W_{\Pi^{-1}(n)}\bigr)
    = (B_1,\ldots,B_n).
\end{align*}

Moreover,
\begin{align*}
 \EE\left[\phi\left(\sum_{j=1}^n B_j u(f(s_j))\right)\right]
 &=\frac{1}{n!}\sum_{\sigma}
      \EE\left[\phi\left(\sum_{j=1}^n W_{\sigma^{-1}(j)} u(f(s_j))\right)\right]\\
 &=V(f).
\end{align*}
The first equality conditions on $\Pi$ and uses its independence of the weights. The second uses the equality proved for each $\sigma$. The construction is independent of the act, proving (ii).\hfill$\square$

\section{Proof of Proposition~\ref{prop:dp}}\label{app:dp}

Fix an act $f$. Let $x_1,\ldots,x_k$ be the values of $u(f)$ with positive $q$-probability, and write
\[
 A_i=\{s:u(f(s))=x_i\},\qquad q_i=q(A_i),\qquad X_i=P_\alpha(A_i).
\]
The remaining level sets are $P_\alpha$-null almost surely. By \eqref{eq:dp-def},
\[
  (X_1,\ldots,X_k)\sim\operatorname{Dirichlet}(\alpha q_1,\ldots,\alpha q_k),
  \qquad \int_S u(f)\dd P_\alpha=\sum_{i=1}^k X_i x_i
  \quad\text{almost surely}.
\]
If $k=1$ the integral is constant and both entropy problems are minimized at $q$. All three claims then follow directly. Suppose henceforth that $k\ge2$.

\paragraph{Part (i).}
Apply the Markov--Krein identity \citep*[Example~14.36]{ghosal2017} to the positive numbers $x_i-a$. More explicitly, choose $0<c<\min_i(x_i-a)$ and put $y_i=(x_i-a)/c-1$. The identity gives
\[
   \EE\left[\left(1+\sum_i X_i y_i\right)^{-\alpha}\right]
      =\exp\left(-\alpha\sum_i q_i\log(1+y_i)\right).
\]
Since $\sum_i X_i=1$, multiplying by $-c^{-\alpha}$ proves \eqref{eq:mkcr}.

\paragraph{Part (ii).}
By \citet*[Proposition~G.6(ii)--(iii)]{ghosal2017}, the law of $(X_1,\ldots,X_k)$ converges weakly to $\sum_i q_i\delta_{e_i}$ as $\alpha\downarrow0$ and to the point mass at $(q_1,\ldots,q_k)$ as $\alpha\to\infty$, where $e_i$ is the $i$th vertex of the simplex. Integrating the bounded continuous function $z\mapsto\phi(\sum_i z_i x_i)$ against these laws gives the two limits.

\paragraph{Part (iii).}
As $\alpha\downarrow0$, part~(ii) applied to $\phi_\lambda$ gives
\[
   \lim_{\alpha\downarrow0} C_{\alpha,\lambda}(f)
      =-\frac1\lambda\log\int_S e^{-\lambda u(f)}\dd q.
\]
The Gibbs variational principle applied to $-\lambda u(f)$ yields \eqref{eq:forward_kl} \citep*[Proposition~4.7]{polyanskiy2025information}.

For the second limit, we apply \citet*[Corollary~3.1]{perrault2024bound} on the finite space $\{x_1,\ldots,x_k\}$ with base probability $\sum_i q_i\delta_{x_i}$ and function $x\mapsto-\theta x$. This space is compact and the function is continuous, even though the act on $S$ need only be measurable. Multiplying their limit by $-1/\theta$ gives
\begin{equation}\label{eq:dp-simplex}
 \lim_{\alpha\to\infty} C_{\alpha,\alpha\theta}(f)
  =\min_z\left\{\sum_i z_i x_i+
           \frac1\theta\sum_i q_i\log\frac{q_i}{z_i}\right\},
\end{equation}
where $z$ ranges over probability vectors with strictly positive coordinates. A zero coordinate would give infinite cost since every $q_i$ is positive.

It remains to pass from probabilities of utility levels to probabilities on $S$. For $p\ll q$ with finite $R(q\,\|\,p)$, put $z_i=p(A_i)$. Then $z_i>0$ for every $i$ and $\int_S u(f)\dd p=\sum_i z_i x_i$. The chain rule for relative entropy \citep*[Theorem~2.15]{polyanskiy2025information} gives
\[
    R(q\,\|\,p)=\sum_i q_i\log\frac{q_i}{z_i}
       +\sum_i q_i R\bigl(q(\cdot\mid A_i)\,\|\,p(\cdot\mid A_i)\bigr).
\]
The second sum is nonnegative and vanishes at $p=\sum_i z_i q(\cdot\mid A_i)$, which is absolutely continuous with respect to $q$. Thus \eqref{eq:dp-simplex} equals the infimum in \eqref{eq:reverse_kl}.\hfill$\square$

\section{Ancillary results}\label{app:examples}

\subsection{The bootstrap}\label{app:resampling}

\begin{proposition}[The bootstrap]\label{prop:resampling}
Let $q$ be the empirical distribution of $s_1,\ldots,s_n$. Let $Z_1,Z_2,\ldots$ be independent draws from $q$. For each act $f$ and $m\ge1$, write
\[
  M_{f,m}=\frac1m\sum_{j=1}^m u(f(Z_j)),\qquad
  V_m(f)=\EE[\phi(M_{f,m})],\qquad
  \bar u_f=\int_S u(f)\dd q.
\]
The ordinary bootstrap corresponds to $m=n$.
\begin{enumerate}[label=\upshape(\roman*),ref=\theproposition(\roman*)]
    \item\label{it:resample-moments} The mean of $M_{f,m}$ is $\bar u_f$ and its variance is $\Var_q(u(f))/m$. For the empirical distribution $P$ of the $m$ draws, $\Var(P(A))=q(A)(1-q(A))/m$ for every event $A$.

    \item\label{it:resample-spread} If the distribution of $u(f)$ under $q$ is a mean-preserving spread of that of $u(g)$, then $M_{f,m}$ is a mean-preserving spread of $M_{g,m}$. In particular, $V_m(g)\ge V_m(f)$ whenever $\phi$ is concave.

    \item\label{it:resample-approx} Allowing $q$ to be any empirical distribution of $n$ observations, fix an act $f$. If $\phi$ is twice continuously differentiable with $\phi'>0$ on $u(X)$, then, as $n\to\infty$,
    \[
        \phi^{-1}(V_n(f))
          =\bar u_f+\frac{1}{2n}
                  \frac{\phi''(\bar u_f)}{\phi'(\bar u_f)}\Var_q(u(f))
                  +o(1/n).
    \]
\end{enumerate}
\end{proposition}

\begin{proof}
\emph{Part (i).} The mean and variance follow by independence. Applying the same calculation to the average of the indicators $\one_A(Z_j)$ gives the variance of $P(A)$.

\emph{Part (ii).} Convex order is preserved under sums of independent random variables \citep*[Theorem~3.A.12(d)]{shaked2007stochastic}. Apply this result to the $m$ draws for each act and divide both sums by $m$. The preference comparison follows by concavity of $\phi$.

\emph{Part (iii).} The empirical distribution $q$ may change with $n$. The interval $K=[\min_S u(f),\max_S u(f)]$ is fixed, however, and contains both $\bar u_f$ and every realization of $M_{f,n}$. If $u(f)$ is constant, the formula is exact. Otherwise, write $D_n=M_{f,n}-\bar u_f$. By part~(i),
\[
    \EE[D_n]=0,\qquad
    \EE[D_n^2]=\frac{\Var_q(u(f))}{n}.
\]
In the expansion of the fourth power of the sum of the centered draws, a term has zero expectation whenever one of its indices appears only once. The remaining terms have either four identical indices or two pairs of identical indices. There are $n$ terms of the first kind and $6\binom n2$ of the second. Hence
\[
   \EE[D_n^4]
     =\frac{n\EE[(u(f(Z_1))-\bar u_f)^4]+3n(n-1)\Var_q(u(f))^2}{n^4}
     =O(n^{-2}),
\]
where the bound depends only on the length of $K$.

Taylor's formula gives
\[
 \phi(M_{f,n})=\phi(\bar u_f)+\phi'(\bar u_f)D_n+
                  \tfrac12\phi''(\bar u_f)D_n^2+R_n .
\]
Let $\omega(\delta)$ be the largest difference in absolute value between the values of $\phi''$ at two points of $K$ at distance at most $\delta$. Then $|R_n|\le \tfrac12 D_n^2\omega(|D_n|)$. On $\{|D_n|>\delta\}$ we have $D_n^2\le D_n^4/\delta^2$. Splitting the expectation at $\delta$ gives
\[
   \EE[|R_n|]\le \tfrac12\omega(\delta)\EE[D_n^2]
                +\frac{\max_K|\phi''|}{\delta^2}\EE[D_n^4].
\]
Multiply by $n$ and let $n$ tend to infinity. The second term tends to zero, and $n\EE[D_n^2]$ stays bounded. Now let $\delta$ decrease to zero. Uniform continuity of $\phi''$ on $K$ gives $\omega(\delta)\to0$. Consequently,
\[
   V_n(f)-\phi(\bar u_f)
        =\frac{\phi''(\bar u_f)}{2n}\Var_q(u(f))+o(1/n).
\]
By the mean value theorem the left side equals
$\phi'(t_n)(\phi^{-1}(V_n(f))-\bar u_f)$ for some $t_n$ between $\bar u_f$ and $\phi^{-1}(V_n(f))$. Since $\min_K\phi'>0$, the distance between these two points is $O(1/n)$. Uniform continuity of $\phi'$ on $K$ then gives $\phi'(t_n)-\phi'(\bar u_f)\to0$. Dividing by $\phi'(t_n)$ proves the approximation.
\end{proof}

\begin{proposition}[Exchangeable weights]\label{prop:weights}
Let $q$ be the empirical distribution of $s_1,\ldots,s_n$ and let $P=\sum_{i=1}^n B_i\delta_{s_i}$.
\begin{enumerate}[label=\upshape(\roman*),ref=\theproposition(\roman*)]
    \item\label{it:weights-counts} The $m$-out-of-$n$ bootstrap is obtained by taking $B_i=N_i/m$, where $(N_1,\ldots,N_n)$ is multinomial with $m$ trials and cell probabilities $1/n$. These weights are exchangeable.

    \item\label{it:weights-bayes} Under the Bayesian bootstrap the prior has full $q$-support. For every event $A$,
    \[
        \EE[P(A)]=q(A),\qquad \Var(P(A))=\frac{q(A)(1-q(A))}{n+1}.
    \]
    If $A$ occurs once in $n>1$ observations, $P(A)$ has the $\operatorname{Beta}(1,n-1)$ distribution.
\end{enumerate}
\end{proposition}

\begin{proof}
\emph{Part (i).} The counts of $m$ independent uniform draws from $\{1,\ldots,n\}$ have a multinomial distribution with equal cell probabilities. Permuting the indices therefore leaves their joint distribution unchanged.

\emph{Part (ii).} By aggregation, if the cells of a partition contain $n_1,\ldots,n_k$ observations, all positive, the vector of their probabilities has law $\operatorname{Dirichlet}(n_1,\ldots,n_k)$ \citep*[Section~4.7 and Proposition~G.3]{ghosal2017}. This law has full support on the simplex. In particular, if $0<q(A)<1$, then $P(A)$ has distribution $\operatorname{Beta}(nq(A),n(1-q(A)))$. The formulas follow from the beta moments \citep*[Corollary~G.4]{ghosal2017}. Otherwise $P(A)=q(A)$ almost surely.
\end{proof}

\subsection{Forward versus reverse entropy}\label{app:entropy}

\begin{proposition}[Forward and reverse entropy]\label{prop:entropy}
Let $q$ be nonatomic and let $\lambda,\theta>0$. Consider the multiplier and reverse-entropy criteria in \eqref{eq:forward_kl} and \eqref{eq:reverse_kl}, respectively.
\begin{enumerate}[label=\upshape(\roman*),ref=\theproposition(\roman*)]
    \item\label{it:entropy-dual} The reverse-entropy criterion admits the representation \eqref{eq:reverse_dual}, where $\log 0=-\infty$.

    \item\label{it:entropy-sure} Multiplier preferences satisfy Savage's Sure-Thing Principle. Reverse-entropy preferences violate it.
\end{enumerate}
\end{proposition}

\begin{proof}
\emph{Part (i).} Apply \citet*[Theorem~4.2]{ben2007old} with divergence generator
\[
    g(r)=\frac{r-1-\log r}{\theta}\quad(r>0),\qquad
    g(r)=+\infty\quad(r\le0).
\]
For $p\ll q$, integrating $g(\dd p/\dd q)$ under $q$ gives $R(q\,\|\,p)/\theta$. The convex conjugate of $g$ is $g^*(t)=-\log(1-\theta t)/\theta$ for $t<1/\theta$ and $+\infty$ otherwise. Substituting in their formula
\[
      \sup_b\left\{b-\int_S g^*(b-u(f))\dd q\right\}
\]
and writing $b=\eta+1/\theta$ gives \eqref{eq:reverse_dual}.

For use in part~(ii), suppose $u(f)$ takes value $x_i$ on cell $i$ of a partition with cell probabilities $q_i>0$. The $x_i$ need not be distinct. Differentiating the objective in \eqref{eq:reverse_dual} shows that its maximizer solves
\begin{equation}\label{eq:burg-normalization}
                  \sum_i\frac{q_i}{x_i-\eta}=\theta.
\end{equation}
The left side increases continuously from zero to infinity on $(-\infty,\min_i x_i)$, so there is a unique solution.

\emph{Part (ii).} Multiplier preferences rank acts by $\int_S -e^{-\lambda u(f)}\dd q$. On any event where the two acts coincide their contributions to the difference of the integrals cancel. Changing their common consequences on that event preserves the ranking.

For reverse entropy, the implicit function theorem applies to \eqref{eq:burg-normalization}, since $\sum_i q_i/(x_i-\eta)^2>0$. Differentiating \eqref{eq:reverse_dual} at the optimum gives the partial derivative $q_i/(\theta(x_i-\eta))>0$ with respect to $x_i$. The term involving the derivative of $\eta$ vanishes by \eqref{eq:burg-normalization}. Hence the value is continuous and strictly increasing in each coordinate.

Partition $S$ into three events of equal $q$-probability, using nonatomicity. Choose $a$ in the interior of $u(X)$ and $h>0$ so small that $[a-h,a+h]$ lies in that interior. Consider two acts with respective utility profiles
\[
                     (a-h,a+h,c),\qquad (b,b,c).
\]
All the required consequences exist since $u(X)$ is an interval. Fix $c=a$. At $b=a-h$ the first act is strictly preferred, and at $b=a+h$ the second is strictly preferred. By continuity there is a $b\in(a-h,a+h)$ giving indifference. Fix this $b$.

The two maximizing multipliers at indifference must differ. Indeed, if they had a common value $\eta$, equality of the two values in \eqref{eq:reverse_dual} would give
\[
                b-\eta=\sqrt{(a-h-\eta)(a+h-\eta)}.
\]
On the other hand, subtracting the two equations \eqref{eq:burg-normalization} would give
\[
        \frac{1}{b-\eta}
          =\frac12\left(\frac{1}{a-h-\eta}+\frac{1}{a+h-\eta}\right).
\]
Thus $b-\eta$ would be both the geometric mean and the harmonic mean of two distinct positive numbers, which is impossible.

The derivative of each value with respect to the common utility $c$ at $c=a$ is $1/(3\theta(a-\eta))$, evaluated at its own multiplier. These derivatives differ. The difference of the two values therefore vanishes at $c=a$ and has a nonzero derivative there. It has opposite signs just above and just below $a$. Changing only the common consequence on the third event reverses the ranking.
\end{proof}

\begin{proposition}[Rare events]\label{prop:rare}
Let $q$ be nonatomic, let $\lambda,\theta>0$ and let $q(E)=\varepsilon\in(0,1)$.
\begin{enumerate}[label=\upshape(\roman*),ref=\theproposition(\roman*)]
    \item\label{it:rare-cost} For fixed $\delta\in(0,1)$ the least forward entropy $R(p\,\|\,q)$ among laws with $p(E)=\delta$ tends to infinity as $\varepsilon\downarrow0$. The least cost of setting $p(E)=0$ is $-\log(1-\varepsilon)$. Under reverse entropy $R(q\,\|\,p)$, setting $p(E)=0$ has infinite cost, whereas $(1-\delta)q+\delta q(\cdot\mid E)$ has cost at most $-\log(1-\delta)$.

    \item\label{it:rare-loss} Suppose the utility of $f_\varepsilon$ is $a-d$ on $E$ and $a$ elsewhere, where $d>0$. As $\varepsilon\downarrow0$, the multiplier certainty equivalent tends to $a$. Under reverse entropy the minimizing probability of $E$ tends to $\max\{0,1-1/(\theta d)\}$ and the certainty equivalent tends to
    \[
        \begin{cases}
           a, & \theta d\le 1,\\[2pt]
           a-d+(1+\log(\theta d))/\theta, & \theta d>1.
        \end{cases}
    \]
    In the second case the limit is strictly below $a$.

    \item\label{it:rare-gain} If the utility of $f_\varepsilon$ is $a+d$ on $E$ and $a$ elsewhere, with $d>0$, the reverse-entropy certainty equivalent tends to $a$ as $\varepsilon\downarrow0$.
\end{enumerate}
\end{proposition}

\begin{proof}
\emph{Part (i).} By the chain rule on the partition $\{E,E^c\}$, as in Appendix~\ref{app:dp}, the minimum forward entropy subject to $p(E)=\delta$ is
\[
     \delta\log\frac{\delta}{\varepsilon}
     +(1-\delta)\log\frac{1-\delta}{1-\varepsilon}.
\]
It is attained by preserving the conditional probabilities of $q$ on both cells. For fixed $\delta\in(0,1)$ the first term diverges while the second has a finite limit. At $\delta=0$ the expression equals $-\log(1-\varepsilon)$, with $0\log 0=0$.

If $p(E)=0$ then $q\not\ll p$, so $R(q\,\|\,p)=+\infty$. The density of $(1-\delta)q+\delta q(\cdot\mid E)$ with respect to $q$ is bounded below by $1-\delta$. Integrating its negative logarithm under $q$ gives the upper bound $-\log(1-\delta)$.

\emph{Part (ii).} For the loss, the multiplier value is
\[
             a-\frac1\lambda\log(1-\varepsilon+\varepsilon e^{\lambda d}),
\]
which tends to $a$. By \eqref{eq:dp-simplex}, the reverse-entropy problem reduces to minimizing
\[
     a-dz+\frac1\theta\left[
       \varepsilon\log\frac{\varepsilon}{z}
       +(1-\varepsilon)\log\frac{1-\varepsilon}{1-z}\right]
\]
over probabilities $z\in(0,1)$ of $E$. The objective is strictly convex and diverges at both endpoints. Its unique minimizer $z_\varepsilon$ satisfies
\[
  0=-d+\frac1\theta\left(-\frac{\varepsilon}{z_\varepsilon}
                       +\frac{1-\varepsilon}{1-z_\varepsilon}\right),
  \qquad
  z_\varepsilon-\varepsilon=\theta d z_\varepsilon(1-z_\varepsilon).
\]
The quadratic equation has just one positive root,
\[
 z_\varepsilon=
 \frac{\theta d-1+\sqrt{(1-\theta d)^2+4\theta d\varepsilon}}{2\theta d}
       \longrightarrow \max\{0,1-1/(\theta d)\}.
\]
Since $\varepsilon\le z_\varepsilon\le1$, we have
$\varepsilon\log\varepsilon\le\varepsilon\log(\varepsilon/z_\varepsilon)\le0$.
Thus the first entropy term tends to zero. If $\theta d\le1$, then $z_\varepsilon\to0$, so the second term also tends to zero and the value tends to $a$. If $\theta d>1$, then $1-z_\varepsilon\to1/(\theta d)$. The second term inside the brackets tends to $\log(\theta d)$, and $a-dz_\varepsilon\to a-d+1/\theta$. This gives the stated limit, which is strictly below $a$ since $\log(\theta d)<\theta d-1$. At $\varepsilon=0$ every admissible $p\ll q$ assigns the loss probability zero and the value is $a$. Hence the discontinuity.

\emph{Part (iii).} For a gain, every admissible law gives expected utility at least $a$ and the penalty is nonnegative. Choosing $p=q$ gives the upper bound $a+\varepsilon d$. Both bounds tend to $a$.
\end{proof}

\newpage
\bibliography{refs12}

@article{machina1992,
  title={A more robust definition of subjective probability},
  author={Machina, Mark J and Schmeidler, David},
  journal={Econometrica},
  volume={60},
  number={4},
  pages={745--780},
  year={1992},
  publisher={JSTOR}
}

@article{al2014parametric,
  title={Parametric representation of preferences},
  author={Al-Najjar, Nabil I and De Castro, Luciano},
  journal={Journal of Economic Theory},
  volume={150},
  pages={642--667},
  year={2014},
  publisher={Elsevier}
}

@book{shaked2007stochastic,
  title={Stochastic orders},
  author={Shaked, Moshe and Shanthikumar, J George},
  year={2007},
  publisher={Springer}
}

@article{duchi2021,
  title={Learning models with uniform performance via distributionally robust optimization},
  author={Duchi, John C and Namkoong, Hongseok},
  journal={The Annals of Statistics},
  volume={49},
  number={3},
  pages={1378--1406},
  year={2021},
  publisher={Institute of Mathematical Statistics}
}

@article{hansen2001robust,
  title={Robust control and model uncertainty},
  author={Hansen, Lars Peter and Sargent, Thomas J},
  journal={American Economic Review},
  volume={91},
  number={2},
  pages={60--66},
  year={2001},
  publisher={American Economic Association}
}

@book{polyanskiy2025information,
  title={Information theory: From coding to learning},
  author={Polyanskiy, Yury and Wu, Yihong},
  year={2025},
  publisher={Cambridge University Press}
}

@article{strzalecki2011axiomatic,
  title={Axiomatic foundations of multiplier preferences},
  author={Strzalecki, Tomasz},
  journal={Econometrica},
  volume={79},
  number={1},
  pages={47--73},
  year={2011},
  publisher={Wiley Online Library}
}

@article{maccheroni2006ambiguity,
  title={Ambiguity aversion, robustness, and the variational representation of preferences},
  author={Maccheroni, Fabio and Marinacci, Massimo and Rustichini, Aldo},
  journal={Econometrica},
  volume={74},
  number={6},
  pages={1447--1498},
  year={2006},
  publisher={Wiley Online Library}
}

@article{ben2007old,
  title={An old-new concept of convex risk measures: The optimized certainty equivalent},
  author={Ben-Tal, Aharon and Teboulle, Marc},
  journal={Mathematical Finance},
  volume={17},
  number={3},
  pages={449--476},
  year={2007},
  publisher={Wiley Online Library}
}

@article{huber1964,
  title={Robust estimation of a location parameter},
  author={Huber, Peter J.},
  journal={The Annals of Mathematical Statistics},
  volume={35},
  number={1},
  pages={73--101},
  year={1964}
}

@article{berger1986,
  title={Robust {Bayes} and empirical {Bayes} analysis with $\varepsilon$-contaminated priors},
  author={Berger, James and Berliner, L. Mark},
  journal={The Annals of Statistics},
  volume={14},
  number={2},
  pages={461--486},
  year={1986}
}

@article{epstein1994,
  title={Intertemporal asset pricing under {Knightian} uncertainty},
  author={Epstein, Larry G. and Wang, Tan},
  journal={Econometrica},
  volume={62},
  number={2},
  pages={283--322},
  year={1994}
}

@article{nishimura2006,
  title={An axiomatic approach to $\varepsilon$-contamination},
  author={Nishimura, Kiyohiko G. and Ozaki, Hiroyuki},
  journal={Economic Theory},
  volume={27},
  number={2},
  pages={333--340},
  year={2006}
}

@article{chateauneuf2007,
  title={Choice under uncertainty with the best and worst in mind: {Neo}-additive capacities},
  author={Chateauneuf, Alain and Eichberger, J{\"u}rgen and Grant, Simon},
  journal={Journal of Economic Theory},
  volume={137},
  number={1},
  pages={538--567},
  year={2007}
}

@article{kopylov2015,
  title={Subjective probability, confidence, and {Bayesian} updating},
  author={Kopylov, Igor},
  journal={Economic Theory},
  volume={62},
  number={4},
  pages={635--658},
  year={2016}
}

@article{efron1979,
  title={Bootstrap methods: {Another} look at the jackknife},
  author={Efron, Bradley},
  journal={The Annals of Statistics},
  volume={7},
  number={1},
  pages={1--26},
  year={1979}
}

@article{praestgaard1993,
  title={Exchangeably weighted bootstraps of the general empirical process},
  author={Pr{\ae}stgaard, Jens and Wellner, Jon A.},
  journal={The Annals of Probability},
  volume={21},
  number={4},
  pages={2053--2086},
  year={1993}
}

@article{rubin1981,
  title={The {Bayesian} bootstrap},
  author={Rubin, Donald B.},
  journal={The Annals of Statistics},
  volume={9},
  number={1},
  pages={130--134},
  year={1981}
}

@article{ferguson1973,
  title={A {Bayesian} analysis of some nonparametric problems},
  author={Ferguson, Thomas S.},
  journal={The Annals of Statistics},
  volume={1},
  number={2},
  pages={209--230},
  year={1973}
}

@article{sethuraman1994,
  title={A constructive definition of {Dirichlet} priors},
  author={Sethuraman, Jayaram},
  journal={Statistica Sinica},
  volume={4},
  number={2},
  pages={639--650},
  year={1994}
}

@article{pitman1997,
  title={The two-parameter {Poisson--Dirichlet} distribution derived from a stable subordinator},
  author={Pitman, Jim and Yor, Marc},
  journal={The Annals of Probability},
  volume={25},
  number={2},
  pages={855--900},
  year={1997}
}

@article{cifarelli1990,
  title={Distribution functions of means of a {Dirichlet} process},
  author={Cifarelli, Donato Michele and Regazzini, Eugenio},
  journal={The Annals of Statistics},
  volume={18},
  number={1},
  pages={429--442},
  year={1990}
}

@article{ergin2009,
  title={A theory of subjective compound lotteries},
  author={Ergin, Haluk and Gul, Faruk},
  journal={Journal of Economic Theory},
  volume={144},
  number={3},
  pages={899--929},
  year={2009}
}

@article{neilson2010,
  title={A simplified axiomatic approach to ambiguity aversion},
  author={Neilson, William S.},
  journal={Journal of Risk and Uncertainty},
  volume={41},
  number={2},
  pages={113--124},
  year={2010}
}

@article{kallenberg1975,
  title={On symmetrically distributed random measures},
  author={Kallenberg, Olav},
  journal={Transactions of the American Mathematical Society},
  volume={202},
  pages={105--121},
  year={1975}
}

@book{hansen2008,
  title={Robustness},
  author={Hansen, Lars Peter and Sargent, Thomas J.},
  publisher={Princeton University Press},
  address={Princeton, NJ},
  year={2008}
}

@book{ghosal2017,
  title={Fundamentals of Nonparametric Bayesian Inference},
  author={Ghosal, Subhashis and van der Vaart, Aad},
  publisher={Cambridge University Press},
  address={Cambridge},
  year={2017}
}

@incollection{pitman1996,
  title={Some developments of the {Blackwell--MacQueen} urn scheme},
  author={Pitman, Jim},
  editor={Ferguson, Thomas S. and Shapley, Lloyd S. and MacQueen, James B.},
  booktitle={Statistics, Probability and Game Theory: Papers in Honor of David Blackwell},
  series={IMS Lecture Notes--Monograph Series},
  volume={30},
  pages={245--267},
  publisher={Institute of Mathematical Statistics},
  address={Hayward, CA},
  year={1996}
}

@book{kallenberg2005,
  title={Probabilistic Symmetries and Invariance Principles},
  author={Kallenberg, Olav},
  publisher={Springer},
  address={New York},
  year={2005}
}

@book{kallenberg2017,
  title={Random Measures, Theory and Applications},
  author={Kallenberg, Olav},
  publisher={Springer},
  address={Cham},
  year={2017}
}

@article{bissiri2014support,
  author={Bissiri, Pier Giovanni and Ongaro, Andrea},
  title={On the topological support of species sampling priors},
  journal={Electronic Journal of Statistics},
  volume={8},
  number={1},
  pages={861--882},
  year={2014},
  doi={10.1214/14-EJS912}
}

@misc{perrault2024bound,
  author={Perrault, Pierre and Belomestny, Denis and M{\'e}nard, Pierre and Moulines, {\'E}ric and Naumov, Alexey and Tiapkin, Daniil and Valko, Michal},
  title={A new bound on the cumulant generating function of {Dirichlet} processes},
  year={2024},
  howpublished={arXiv:2409.18621},
  doi={10.48550/arXiv.2409.18621}
}

@article{klibanoff2005,
  author={Klibanoff, Peter and Marinacci, Massimo and Mukerji, Sujoy},
  title={A smooth model of decision making under ambiguity},
  journal={Econometrica},
  volume={73},
  number={6},
  pages={1849--1892},
  year={2005},
  doi={10.1111/j.1468-0262.2005.00640.x}
}

@article{bental2013,
  author={Ben-Tal, Aharon and den Hertog, Dick and De Waegenaere, Anja and Melenberg, Bertrand and Rennen, Gijs},
  title={Robust solutions of optimization problems affected by uncertain probabilities},
  journal={Management Science},
  volume={59},
  number={2},
  pages={341--357},
  year={2013},
  doi={10.1287/mnsc.1120.1641}
}

@inproceedings{barilettoho2024,
  author    = {Bariletto, Nicola and Ho, Nhat},
  title     = {{Bayesian} Nonparametrics Meets Data-Driven Distributionally Robust Optimization},
  booktitle = {Advances in Neural Information Processing Systems},
  volume    = {37},
  pages     = {36438--36470},
  year      = {2024},
  doi       = {10.52202/079017-1149}
}

@misc{bariletto2025,
  author       = {Bariletto, Nicola and Nguyen, Khai and Ho, Nhat},
  title        = {Data-Driven {DRO} and Economic Decision Theory: An Analytical Synthesis with {Bayesian} Nonparametric Advancements},
  howpublished = {arXiv:2405.13160},
  year         = {2025}
}

@article{cerreiavioglio2012,
  author  = {Cerreia-Vioglio, Simone and Maccheroni, Fabio and Marinacci, Massimo and Montrucchio, Luigi},
  title   = {Probabilistic sophistication, second order stochastic dominance and uncertainty aversion},
  journal = {Journal of Mathematical Economics},
  volume  = {48},
  number  = {5},
  pages   = {271--283},
  year    = {2012}
}

@article{cerreiavioglio2013,
  author  = {Cerreia-Vioglio, Simone and Maccheroni, Fabio and Marinacci, Massimo and Montrucchio, Luigi},
  title   = {Ambiguity and robust statistics},
  journal = {Journal of Economic Theory},
  volume  = {148},
  number  = {3},
  pages   = {974--1049},
  year    = {2013}
}

@article{cerreiavioglio2026,
  author  = {Cerreia-Vioglio, Simone and Hansen, Lars Peter and Maccheroni, Fabio and Marinacci, Massimo},
  title   = {Making decisions under model misspecification},
  journal = {The Review of Economic Studies},
  volume  = {93},
  number  = {2},
  pages   = {892--925},
  year    = {2026},
  doi     = {10.1093/restud/rdaf046}
}

@article{denti2022,
  author  = {Denti, Tommaso and Pomatto, Luciano},
  title   = {Model and predictive uncertainty: A foundation for smooth ambiguity preferences},
  journal = {Econometrica},
  volume  = {90},
  number  = {2},
  pages   = {551--584},
  year    = {2022},
  doi     = {10.3982/ECTA18009}
}

@article{ellsberg1961,
  author  = {Ellsberg, Daniel},
  title   = {Risk, ambiguity, and the {Savage} axioms},
  journal = {The Quarterly Journal of Economics},
  volume  = {75},
  number  = {4},
  pages   = {643--669},
  year    = {1961}
}

@article{epstein1999,
  author  = {Epstein, Larry G.},
  title   = {A definition of uncertainty aversion},
  journal = {The Review of Economic Studies},
  volume  = {66},
  number  = {3},
  pages   = {579--608},
  year    = {1999}
}

@article{gilboa1989,
  author  = {Gilboa, Itzhak and Schmeidler, David},
  title   = {Maxmin expected utility with non-unique prior},
  journal = {Journal of Mathematical Economics},
  volume  = {18},
  number  = {2},
  pages   = {141--153},
  year    = {1989}
}

@article{lam2019,
  author  = {Lam, Henry},
  title   = {Recovering best statistical guarantees via the empirical divergence-based distributionally robust optimization},
  journal = {Operations Research},
  volume  = {67},
  number  = {4},
  pages   = {1090--1105},
  year    = {2019},
  doi     = {10.1287/opre.2018.1786}
}

@article{machina1995,
  author  = {Machina, Mark J. and Schmeidler, David},
  title   = {Bayes without {Bernoulli}: Simple conditions for probabilistically sophisticated choice},
  journal = {Journal of Economic Theory},
  volume  = {67},
  number  = {1},
  pages   = {106--128},
  year    = {1995}
}

@article{marinacci2015,
  author  = {Marinacci, Massimo},
  title   = {Model uncertainty},
  journal = {Journal of the European Economic Association},
  volume  = {13},
  number  = {6},
  pages   = {1022--1100},
  year    = {2015}
}

@article{shen2026,
  author  = {Shen, Yi and Van Oosten, Zachary and Wang, Ruodu},
  title   = {Partial law invariance and risk measures},
  journal = {Management Science},
  volume  = {72},
  number  = {7},
  pages   = {6251--6266},
  year    = {2026},
  doi     = {10.1287/mnsc.2024.06518}
}

@article{wang2016,
  author  = {Wang, Zizhuo and Glynn, Peter W. and Ye, Yinyu},
  title   = {Likelihood robust optimization for data-driven problems},
  journal = {Computational Management Science},
  volume  = {13},
  number  = {2},
  pages   = {241--261},
  year    = {2016},
  doi     = {10.1007/s10287-015-0240-3}
}

@article{wang2021,
  author  = {Wang, Ruodu and Ziegel, Johanna F.},
  title   = {Scenario-based risk evaluation},
  journal = {Finance and Stochastics},
  volume  = {25},
  number  = {4},
  pages   = {725--756},
  year    = {2021},
  doi     = {10.1007/s00780-021-00460-9}
}

@book{kechris1995,
  author    = {Kechris, Alexander S.},
  title     = {Classical Descriptive Set Theory},
  series    = {Graduate Texts in Mathematics},
  volume    = {156},
  publisher = {Springer},
  address   = {New York},
  year      = {1995}
}

\end{document}